%% file: paper.tex
\providecommand{\fullversion}{1}
\documentclass[conference,10pt,a4paper]{IEEEtran}
\usepackage{amsmath,amssymb,amsthm}
\usepackage{cite}
\usepackage[hidelinks]{hyperref}
\usepackage{tikz}
\newtheorem{theorem}{Theorem}
\newtheorem{corollary}{Corollary}
\newtheorem{lemma}{Lemma}
\newtheorem{proposition}{Proposition}
\newcommand{\E}{\mathbb E}
\newcommand{\cX}{\mathcal X}
\newcommand{\one}{\mathbf 1}
\newcommand{\G}{G_n}
\newcommand{\U}{U_n}
\DeclareMathOperator{\Bin}{Bin}
\DeclareMathOperator{\supp}{supp}
\makeatletter
\renewcommand{\@IEEEabskeysecsize}{\normalsize}
\makeatother
\AddToHook{env/thebibliography/before}{\let\savedfootnotesize\footnotesize
  \let\footnotesize\normalsize}
\AddToHook{env/thebibliography/after}{\let\footnotesize\savedfootnotesize}
\begin{document}
\title{Joint Coding from Masked Predictions}
\author{
\IEEEauthorblockN{
Haoyu Zhang$^{1,\dagger}$,
Yunhe Li$^{2,\dagger}$,
Tao Jiang$^{3,\dagger}$, and
Linqi Song$^{2,*}$}
\IEEEauthorblockA{
$^{1}$Department of Mathematics,
University of California San Diego, La Jolla, CA, USA\\
$^{2}$Department of Computer Science,
City University of Hong Kong, Hong Kong\\
$^{3}$School of Computer Science and Technology,
University of Chinese Academy of Sciences, Beijing, China\\
$^{\dagger}$These authors contributed equally to this work.
\qquad
$^{*}$Corresponding author
(\href{mailto:linqi.song@cityu.edu.hk}
{\texttt{linqi.song@cityu.edu.hk}})
}
}
\maketitle

\begin{abstract}
A masked predictor estimates the distribution of a
missing symbol from the visible ones. We study how
well we can compress a record of $n$ symbols using
only these predictions.

The answer depends on how often different numbers
of symbols are visible during evaluation. Even when
every number is possible, the excess log loss per
record can vanish while the worst-case coding overhead
per symbol stays positive.

For a fixed finite alphabet and a fixed positive
tolerance on excess log loss per record, we determine
the smallest worst-case overhead above entropy to
within $O(\log n)$ bits.

Suppose each evaluation draws a revealing rate from
a fixed distribution and reveals each nontarget symbol
independently at that rate. We show that the overhead,
as a fraction of maximum entropy, converges to the
length of the largest gap in the possible rates.

We further show how to reallocate a prescribed fraction
of evaluations to minimize this limit. Targeting larger
gaps can reduce the overhead per symbol even when
this fraction tends to zero.
\end{abstract}

\section{Introduction}

A \emph{masked predictor} estimates the distribution of
one missing symbol given some of the others in a record.
We study when a small average prediction error guarantees
that we can compress the entire record close to its entropy.

Suppose we encode $n$ symbols one at a time, predicting
each from the preceding ones. The expected number of
bits above entropy is the sum of the \emph{excess log
losses} at the $n$ steps, each measured relative to
the true conditional distribution.

The difficulty is that this code uses each number of
visible symbols from $0$ to $n-1$ exactly once, while
an evaluation may concentrate on a narrow range of
these counts. Large errors over many consecutive steps
can then contribute little to the average evaluation
loss but add substantially to the coding overhead.

The encoder can sometimes reduce this overhead by
using fewer of the preceding symbols. Doing so may let
it rely on more frequently evaluated predictions, but
it may also lose useful information.

We seek the smallest worst-case overhead attainable
from these predictions and study how much we can
reduce it by reallocating a fraction of evaluations.

\subsection{Related Work}

Aharoni and Pfister~\cite[Eq.~(9), Prop.~3.2]{aharoni2026}
relate a joint model's expected code length to its
prediction losses across masking rates. Other work
constructs joint distributions from conditional
predictions~\cite{heckerman2000,torroba2023}. We seek
coding guarantees even when the available predictions
fit several joint distributions~\cite{gelman1993,gelman1999}
or none~\cite{arnold1998,majid2025}.

Under suitable assumptions, prediction errors for single
symbols~\cite{koehler2023} or blocks~\cite{li2024} can
bound the error in the joint distribution. Cai and
Shi~\cite[Sec.~5, App.~B.7]{cai2026} show that accurate
predictions can reveal little about how often different
types of records occur. When all symbols are hidden,
their recovery bound for arbitrary sources uses the
joint probability of the record. In our setting, hiding all symbols only allows us to evaluate the marginal distribution of
a single symbol.

When one predictor performs well for several sources,
a code built from it must serve them all. For our lower
bounds, we use secret sharing~\cite{yamamoto,yoshida2012,farras2017}
and wiretap codes~\cite{ozarowwyner,subramanian2009}
to control how much each subset of symbols reveals
about the source~\cite{ilw,chenyeung}. The mutual
information between the record and the source index
bounds coding overhead from below~\cite{merhav1995}.

The masking schedule determines how often we test
cases where these sources assign different probabilities
to the target symbol. Previous work studies how schedules
affect training~\cite{uria2014,ou2025,maskgit}
and the speed and accuracy of generation~\cite{lavenant2025,chen2026}.
We study how to schedule evaluations to reduce coding
overhead.

\subsection{Contributions}

\begin{itemize}
\item \emph{A coding guarantee.}
For any $C\ge0$, we construct a code whose overhead
is at most $C$ times the excess log loss plus a
penalty that depends on $C$ and the evaluation weights.
For each $C$, this penalty is optimal over sufficiently
large finite fields (Theorem~\ref{thm:finite}).

\item \emph{Tightness of the coding bound.}
For a given loss tolerance, we choose $C$ to minimize
the bound in Theorem~\ref{thm:finite}. For a fixed
alphabet and a fixed positive loss tolerance per record,
the resulting bound is within $O(\log n)$ bits of the
smallest worst-case overhead (Theorem~\ref{thm:budget}).
We also characterize when the overhead per symbol
vanishes (Corollary~\ref{cor:criterion}).

    \item \emph{Evaluation design.}
    When symbols are revealed independently at a sampled
    rate, the largest gap in possible rates determines
    the limiting overhead per symbol
    (Corollary~\ref{cor:rates}). We derive an asymptotically
    optimal way to reallocate evaluations and show when
    targeting larger gaps improves on choosing the
    number of visible symbols uniformly
    (Theorem~\ref{thm:design} and
    Corollary~\ref{cor:uniform}).
\end{itemize}

\section{Problem Setting}\label{sec:setting}

Let $X=(X_1,\ldots,X_n)\sim P$ be a random record of
$n\ge1$ symbols from an alphabet $\cX$ of size $q\ge2$.
The source distribution $P$ is arbitrary and unknown.
All logs are base two, and $h=\log q$ is the maximum
entropy per symbol.

\emph{Masked predictions.}
A query $(i,S)$ specifies a target position
$i\in[n]=\{1,\ldots,n\}$ and visible positions
$S\subseteq[n]\setminus\{i\}$.
Given $X_S=x_S$, a masked predictor $f$ returns a
distribution $f_{i,S}(\cdot\mid x_S)$ for $X_i$.
We call $f$ \emph{consistent} if it agrees with the
conditionals of some joint law $Q$ whenever
$Q(X_S=x_S)>0$. We allow inconsistent predictors.

\emph{Evaluation.}
A \emph{test} is a distribution over queries specified
by nonnegative evaluation weights $w=(w_0,\ldots,w_{n-1})$
summing to $n$. Independently of $X$, we draw the
\emph{visible length} $k=|S|$ with probability $w_k/n$,
then choose $i$ uniformly from $[n]$ and $S$ uniformly
among the $k$-subsets of $[n]\setminus\{i\}$.

For every $k$, even if $w_k=0$, these uniform choices
define the excess log loss at length $k$,
\begin{equation}\label{eq:layer}
 r_k(P,f)=\E_{\substack{i,S,X_S\\ |S|=k}}
 D\big(P_{i\mid S}(\cdot\mid X_S)\,\|\,f_{i,S}(\cdot\mid X_S)\big),
\end{equation}
where $P_{i\mid S}$ is the true conditional law of
$X_i$ given $X_S$ and $D$ denotes KL divergence.
Assigning zero probability to a possible outcome incurs
infinite loss.

For any nonnegative weights $w$, the weighted excess
log loss is
\[
 R_w(P,f)=\sum_{k:w_k>0}w_k r_k(P,f).
\]
For a test, this is the excess log loss per record,
or $n$ times the mean per query. Given a loss tolerance
$\epsilon\ge0$ in bits per record, we assume
\begin{equation}\label{eq:source}
 R_w(P,f)\le\epsilon.
\end{equation}

\emph{Joint coding.}
A \emph{converter} $\Phi$ is a measurable map from the full
prediction table $f$ to a coding distribution
$\widehat Q=\Phi(f)$ on $\cX^n$. It knows $w$ and
$\epsilon$ and may use untested predictions, but has
no access to $P$ or additional samples.

Under ideal coding, the \emph{redundancy} is the expected
number of extra bits above entropy,
\begin{equation}\label{eq:joint}
 \E_P[-\log\widehat Q(X)]-H_P(X)=D(P\|\widehat Q).
\end{equation}
The \emph{minimax redundancy} is the smallest worst-case
redundancy over all converters,
\begin{equation}\label{eq:gn}
 \G(w,\epsilon)=\inf_{\Phi}\ \sup_{P,f:\,R_w(P,f)\le\epsilon}
 D(P\|\Phi(f)).
\end{equation}

\section{Main Results}\label{main}
\subsection{From Local Predictions to a Joint Code}

Sequential coding uses each visible length once, but
the test $w$ may give some lengths little or no weight.
To bound the minimax redundancy in~\eqref{eq:gn}, we
convert $f$ into a predictor whose loss we can control
under arbitrary target weights $v$. For $v_k=1$,
averaging over all orders gives the coding bound
by the chain rule and convexity.

For an integer interval $I=[a,b)$ with
$0\le a\le b\le n$, write $w(I)=\sum_{k\in I}w_k$
and similarly for $v$.

\begin{theorem}[Weighted conversion]\label{thm:finite}
Let $w$ and $v$ be nonnegative weights with arbitrary
sums. For any fixed $C\ge0$, define the largest weight
shortfall over a single interval by
\begin{equation}\label{eq:shortfall}
 M_C=\max_I\{v(I)-Cw(I)\}.
\end{equation}
There exists a rule $f\mapsto g$ such that, for every
$(P,f)$ with $R_w(P,f)<\infty$,
\begin{equation}\label{eq:conversion}
 R_v(P,g)\le C R_w(P,f)+hM_C.
\end{equation}
If $v_k=1$ for all $k$, there exists a converter $\Phi$
with $D(P\|\Phi(f))\le CR_w(P,f)+hM_C$.
If $q\ge n$ is a prime power, $hM_C$ is optimal in both
bounds even for consistent $f$.
\end{theorem}

For fixed $C$, the penalty depends only on the largest
shortfall over a single interval. In particular,
shortfalls over disjoint intervals need not accumulate.

\begin{proof}[Proof sketch]
Let $d_k=\E_{i,S}H_P(X_i\mid X_S)$ for $|S|=k$ and
$r_k=r_k(P,f)$. With $\ell\ge k$ symbols visible,
averaging $f$ over their $k$-subsets gives expected
log loss at most $d_k+r_k\le d_j+r_k$ for $j\le k$,
by convexity and monotonicity of $d_k$.

The queue in Fig.~\ref{fig:queue} limits the weights
on $d_j$ and $r_k$ to $v_j$ and $Cw_k$. At step $k$,
add $v_k$ and remove as much weight as possible up to
$Cw_k$. The backlog satisfies~\cite{lindley1952}
\begin{equation}\label{eq:queue}
 B_{-1}=0,\qquad B_k=(B_{k-1}+v_k-Cw_k)_+.
\end{equation}
Expanding gives $\max_k B_k=M_C$.

\begin{figure}[!t]
\centering
\input{figure-review-v2/queue.tex}
\caption{For $w=(0,2,0,0,3)$ and $v_k=C=1$, the
backlog peaks at two. At $\ell=2$, we use each
visible symbol separately and average the predictions.}
\label{fig:queue}
\end{figure}
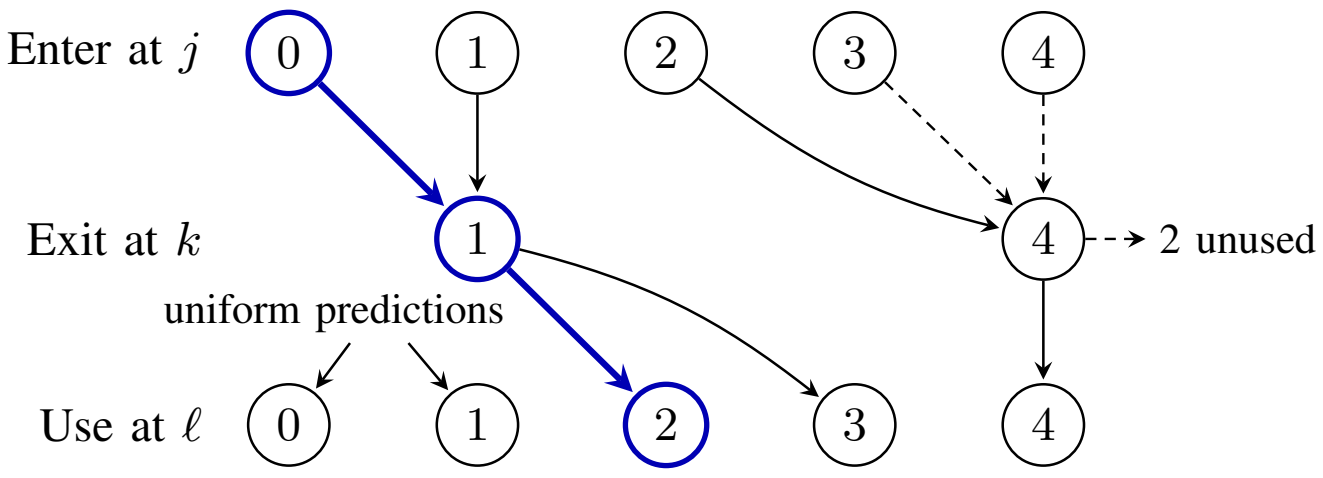

By step $\ell$, at least $\sum_{j\le\ell}v_j-M_C$
units have left. In increasing length order, use uniform
predictions for the first $M_C$ units of target weight,
then assign pieces in exit order. Each piece used at
$\ell$ thus enters at $j$ and exits at $k$ with
$j\le k\le\ell$.
By convexity, mixing the assigned length-$k$ predictions
costs at most $\sum_jv_jd_j+CR_w(P,f)+hM_C$.
Subtracting $\sum_jv_jd_j$ gives~\eqref{eq:conversion}.
Averaging the products of successive predictions over
all orders gives the coding bound by convexity and
the chain rule.

For sharpness, take nested Reed--Solomon codes
$A_a\subseteq A_b$ of dimensions $a,b$~\cite{reedsolomon}
for a maximizing $I=[a,b)$. Let $Z$ be uniform on
$A_b/A_a$, $P_z$ uniform on coset $z$, and $f$ the
conditionals of $Q=\E_ZP_Z$. Interpolation gives
\begin{equation}\label{eq:profile}
 r_k(P_z,f)=h\one\{k\in I\}.
\end{equation}
Thus $R_w(P_z,f)=hw(I)$ and $f$ minimizes mean target
loss at $hv(I)$. For any common code,
\begin{equation}\label{eq:mixture}
 \E_Z D(P_Z\|\widehat Q)=I(Z;X)+D(Q\|\widehat Q).
\end{equation}
Since $X$ determines $Z$, $I(Z;X)=h|I|$, proving
sharpness in both cases.
\end{proof}
To isolate the effect of untested lengths, we first
apply Theorem~\ref{thm:finite} when the loss is bounded
separately at each tested length.

\begin{corollary}[Untested lengths]\label{cor:gap}
Fix a test $w$ and $e\ge0$. Let
$K=\{k\in\{0,\ldots,n-1\}:w_k>0\}$
be the set of tested lengths. Let $L$ be the largest
number of consecutive untested lengths, with $L=0$
if all lengths are tested. There exists a converter
$\Phi$ such that, for every $(P,f)$ satisfying
$r_k(P,f)\le e$ for all $k\in K$,
\begin{equation}\label{eq:gap}
 D(P\|\Phi(f))\le Lh+(n-L)e.
\end{equation}
For $e=0$, the bound is sharp if $q\ge n$ is a
prime power.
\end{corollary}

\begin{proof}
For each $\ell=L,\ldots,n-1$, at least one length in
$[\ell-L,\ell]$ is tested. Choose such a length
$k_\ell$ and let $s_k$ count how often $k$ is chosen.
Then $R_s(P,f)\le(n-L)e$.

For any interval $I=[a,b)$, we have $k_\ell\in I$
whenever $a+L\le\ell<b$. Thus $|I|-s(I)\le L$.
Applying Theorem~\ref{thm:finite} with input weights
$s$, unit target weights and $C=1$ gives~\eqref{eq:gap}.

For sharpness, applying~\eqref{eq:profile}--\eqref{eq:mixture}
to a longest untested interval gives zero loss on $K$
but redundancy at least $Lh$ for some source.
\end{proof}

The bound in~\eqref{eq:gap} depends only on which
lengths are tested. For $b$ tested lengths, even spacing
minimizes $L$ at $\lfloor n/(b+1)\rfloor$. For $e=0$,
the upper bound also follows from~\cite[Prop.~2,
Th.~7]{lavenant2025}.

However, under the average loss constraint~\eqref{eq:source}, even a long interval of tested lengths can hide large prediction errors if its total weight is small.

\subsection{Minimax Redundancy under a Loss Constraint}

With $v_k=1$ and $t=\epsilon/h$, Theorem~\ref{thm:finite}
gives $\G(w,\epsilon)\le h(Ct+M_C)$ for every $C\ge0$.
We first determine how small $Ct+M_C$ can be.

By~\eqref{eq:shortfall}, $|I|\le Cw(I)+M_C$ for every
interval $I$. Hence the length of any interval with
$w(I)\le t$ is a lower bound on $Ct+M_C$ for all $C\ge0$.
Among fixed intervals, the longest such interval gives
the strongest bound.

Allowing the length to vary can improve this bound.
Indeed, $\E|I|\le C\E w(I)+M_C\le Ct+M_C$ whenever
$\E w(I)\le t$. We can therefore choose a longer
interval occasionally, even if its weight exceeds $t$.

For example, if $w_k=1$ for all $k$ and $0<t<1$,
only the empty interval has weight at most $t$.
Choosing a singleton with probability $t$ and the
empty interval otherwise gives $\E w(I)=\E|I|=t$,
improving the lower bound from zero to $t$.

To obtain the strongest such lower bound, we define
\begin{equation}\label{eq:lp}
 \U(w,t)=\max_{\pi:\,\E_\pi w(I)\le t}\E_\pi |I|,
\end{equation}
where $\pi$ ranges over distributions on intervals,
including the empty interval.

By linear programming duality, this lower bound equals
the minimum we seek, $\U(w,t)=\min_{C\ge0}(Ct+M_C)$.
Indeed, the dual minimizes $Ct+B$ subject to $C\ge0$
and $|I|\le Cw(I)+B$ for every interval $I$.
For fixed $C$, the smallest feasible $B$ is $M_C$
by~\eqref{eq:shortfall}. An optimal $\pi$ can be
supported on at most two intervals.
\ifnum\fullversion=1\relax
See Lemma~\ref{lem:lp} in Appendix~\ref{app:budget}
for proofs of both claims.
\fi

For fixed $q$ and $\epsilon>0$, Theorem~\ref{thm:budget}
shows that $h\U(w,t)$ is within $O(\log n)$ bits of
$\G(w,\epsilon)$ uniformly over tests.

\begin{theorem}[Minimax redundancy]\label{thm:budget}
For any test $w$ and $\epsilon>0$, let $t=\epsilon/h$. Then
\begin{equation}\label{eq:sandwich}
 0\le h\U(w,t)-\G(w,\epsilon)
 \le (2d+1)h+\log(6n),
\end{equation}
where $
 d=\left\lceil\frac{2}{h}
 \log\frac{8n^2}{\min\{1,t\}}\right\rceil.$
The same error bound holds even if we require all
predictions in $f$ to come from a single joint
distribution $Q$, which may differ from $P$.
\end{theorem}

As the error bound in~\eqref{eq:sandwich} is uniform
over tests, minimizing $h\U(w,t)$ over any family of
tests gives the smallest achievable minimax redundancy
to within the same additive error.

For fixed $q$ and $\epsilon>0$, the logarithmic order
of the error is sharp. When the test reveals zero or
one symbol with equal probability, the gap is
$\log n+O_{q,\epsilon}(1)$ bits\ifnum\fullversion=1\relax{}
(Proposition~\ref{prop:sharp} in Appendix~\ref{app:budget})%
\else{} (Appendix~B)\fi.

\begin{proof}[Proof sketch]
Optimizing the bound in Theorem~\ref{thm:finite} over
$C$ gives $\G(w,\epsilon)\le h\U(w,t)$.
By~\eqref{eq:mixture}, $\G(w,\epsilon)\ge I(Z;X)$
for any sources $P_Z$ satisfying~\eqref{eq:source}
with a common predictor $f$.

Take an optimal $\pi$ in~\eqref{eq:lp} on at most two
intervals $I_j=[a_j,b_j)$ with probabilities $\pi_j$.
We encode $Z$ using bins of records. Within codebook
$j$, $X$ identifies its bin, yet knowing the bin helps
predict the target mainly at lengths in $I_j$.

For each $j$ with $|I_j|>2d$, form an independent
codebook of $q^{b_j-d}$ records drawn uniformly without
replacement from $\cX^n$, grouped in order into bins
of size $q^{a_j+d}$. Let $Z$ select one bin uniformly
and independently in each codebook. Since~\eqref{eq:lp}
limits only the mean weight, $P_Z$ mixes the codebooks.
For each such $j$, it draws uniformly from its selected
bin with probability $(1-1/n)\pi_j$. With the remaining
probability it draws uniformly from $\cX^n$.
Let $f$ give the conditionals of $\E_Z P_Z$.

For $k<a_j$, the large bins keep the target nearly
uniform on average given the bin and visible symbols.
Searching all codebooks with $b_j\le k$ usually
identifies the record if one of them was used.
Averaging over codebooks and $Z$, collision bounds
and Fano's inequality give
\[
 \E R_w(P_Z,f)\le(1-1/n)h\E_\pi w(I)+\epsilon/(2n)
 \le(1-1/(2n))\epsilon.
\]
Fix codebooks meeting this mean bound. By Markov's
inequality, at least a $1/(2n)$ fraction of indices
satisfy~\eqref{eq:source}.

Keep $f$ fixed and let $Z$ be uniform over these indices.
Each bin probability increases by at most a factor of
$2n$. Given that codebook $j$ was used, $X$ identifies
one of $q^{|I_j|-2d}$ bins, revealing at least
$(|I_j|-2d)h-\log(2n)$ bits. Hiding the choice among
at most three branches costs at most $\log 3$ bits.
Averaging and using $\E_\pi|I|=\U(w,t)\le n$ gives
\[
 \G(w,\epsilon)\ge I(Z;X)\ge h\U(w,t)-(2d+1)h-\log(6n).
 \qedhere
\]
\end{proof}

We next use Theorem~\ref{thm:budget} to characterize
when the redundancy per symbol vanishes as the record
length grows.

\begin{corollary}[Vanishing redundancy per symbol]
\label{cor:criterion}
Fix $q$ and let $t_n=\epsilon_n/h>0$ denote the loss
tolerance in symbol units. Assume $\log^+(1/t_n)=o(n)$,
where $\log^+x=\max\{0,\log x\}$, so that the
approximation error in~\eqref{eq:sandwich} is sublinear.

For any sequence of tests $w$, the minimax redundancy
per symbol $\G(w,\epsilon_n)/n$ tends to zero if and
only if, for every fixed $0<c\le1$,
\begin{equation}\label{eq:criterion}
 \min_{|I|\ge cn}\frac{w(I)}{t_n}\longrightarrow\infty.
\end{equation}
\end{corollary}

\begin{proof}
By~\eqref{eq:sandwich}, it suffices to characterize
when $\U(w,t_n)/n\to0$.

If~\eqref{eq:criterion} holds, every feasible $\pi$
in~\eqref{eq:lp} satisfies $
 \Pr_\pi(|I|\ge cn)
 \le\frac{t_n}{\min_{|I|\ge cn}w(I)}=o(1).$ Since $|I|\le n$, we have $\U(w,t_n)/n\le c+o(1)$
for every $c>0$.

Conversely, if~\eqref{eq:criterion} fails, some interval
of length at least $cn$ has weight at most $Kt_n$
along a subsequence, for fixed $c>0$ and $K\ge1$.
Choosing this interval with probability $1/K$ and
the empty interval otherwise gives
$\U(w,t_n)/n\ge c/K$ along that subsequence.
\end{proof}

For example, suppose each nontarget symbol is revealed
independently with probability $1/2$. Every length has
positive weight. But the total weight of lengths $k<n/4$
decays exponentially, so~\eqref{eq:criterion} fails for
$c=1/4$. To quantify the remaining redundancy, we allow
the revealing rate to vary across queries.

We draw $i$ uniformly and $p$ independently from a
fixed law $\mu$ on $[0,1]$. We reveal each nontarget
symbol independently with probability $p$. Given
$|S|=k$, all queries $(i,S)$ are equally likely. This
is equivalent to the test in Section~\ref{sec:setting}
with weights
\begin{equation}\label{eq:bin}
 w_k=n\int\Pr\{\Bin(n-1,p)=k\}\,d\mu(p).
\end{equation}

As $n$ grows, the fraction of visible symbols
concentrates around $p$. Thus, gaps in the possible
rates give rise to long intervals of rarely tested
lengths. We call a maximal interval $(a,b)\subseteq[0,1]$
with $\mu((a,b))=0$ a \emph{gap}. Denote the gap
lengths by $g_1\ge g_2\ge\cdots$, appending zeros
as needed.

We retain the assumptions of Corollary~\ref{cor:criterion}
and further require $t_n=o(n)$. Thus, for fixed $q$,
we assume
\begin{equation}\label{eq:budget}
 t_n=\epsilon_n/h>0,\quad t_n=o(n),\quad
 \log^+(1/t_n)=o(n).
\end{equation}

\begin{corollary}[Largest gap]\label{cor:rates}
Under~\eqref{eq:bin}--\eqref{eq:budget}, the minimax
redundancy as a fraction of the maximum entropy $nh$
converges to the length of the largest gap,
\begin{equation}\label{eq:rate-limit}
 \lim_{n\to\infty}\frac{\G(w,\epsilon_n)}{nh}=g_1.
\end{equation}
If $\mu((0,1))>0$, exact predictions guarantee
$\G(w,0)=0$ for every $n$.
\end{corollary}

\begin{proof}
By~\eqref{eq:sandwich} and~\eqref{eq:budget}, it suffices
to show that $\U(w,t_n)/n\to g_1$.

For $0<c<g_1$, choose a closed interval of length $c$
strictly inside a gap. By Hoeffding's inequality~\cite{hoeffding},
the lengths $k$ with $k/n$ in this interval have
exponentially small total weight, hence $o(t_n)$.
They therefore form a feasible interval in~\eqref{eq:lp}
for large $n$, giving
$\liminf_{n\to\infty}\U(w,t_n)/n\ge c$.

For the upper bound, take optimal laws on at most two
intervals. Along a subsequence attaining the limsup,
pass to a further subsequence on which the probabilities
and normalized endpoints converge. An interval with
positive limiting probability has weight $O(t_n)=o(n)$.
Its limiting interior cannot contain a support point
of $\mu$, since rates in a small neighborhood of that
point would contribute $\Omega(n)$ by concentration.
Its limiting length is thus at most $g_1$, proving
\eqref{eq:rate-limit}.

Finally, if $\mu((0,1))>0$, every length has positive
weight. Corollary~\ref{cor:gap} with $L=e=0$ then
gives zero redundancy.
\end{proof}

For binary records with a fixed revealing rate $p=1/2$,
every visible length has positive weight.
If $\epsilon_n=0$, predictions must be exact at every
length, giving zero redundancy. But if $\epsilon_n>0$
satisfies~\eqref{eq:budget}, large errors can persist
at rarely tested lengths. Since both gaps have length
$1/2$, the minimax redundancy approaches half a bit
per symbol even as $\epsilon_n\to0$.

Under~\eqref{eq:budget}, the minimax redundancy per
symbol vanishes exactly when there are no gaps
($\supp\mu=[0,1]$). With only $J$ distinct interior
rates, the $J+1$ gaps sum to one, so equal spacing
minimizes the largest gap at $1/(J+1)$.

\subsection{Optimal Allocation of Replacement Queries}

When we can design the entire test, a natural extension
of equal spacing is to draw $p$ uniformly from $[0,1]$.
By~\eqref{eq:bin}, this gives $w_k=1$ for every $k$,
so all visible lengths are equally likely. This test
is optimal for every $n$, achieving a minimax redundancy
of $\min\{\epsilon_n,nh\}$ bits per record
(Appendix~\ref{app:rates}).

To preserve an existing test's emphasis on particular
tasks, we replace only a fraction of its queries.
Uniform replacement may then be suboptimal.

With probability $1-\rho_n$, we use the original
test $w$. Otherwise, we draw the visible length from
a distribution $u$ and choose the target and visible
positions as in Section~\ref{sec:setting}. The modified
test and optimal minimax redundancy are
\begin{equation}\label{eq:new}
 \widetilde w=(1-\rho_n)w+n\rho_n u,\qquad
 \G^\star=\inf_u\G(\widetilde w,\epsilon_n).
\end{equation}
We choose $u$ without knowing $P$ or $f$. The loss
constraint is now $R_{\widetilde w}(P,f)\le\epsilon_n$.

To approximate $\G^\star$ in~\eqref{eq:new} within
the additive error in~\eqref{eq:sandwich}, we minimize
$h\U(\widetilde w,t_n)$ over $u$ by linear programming
(Appendix~%
\ifnum\fullversion=1\relax\ref{app:rates}\else C\fi).
For each $u$, $\U(\widetilde w,t_n)$ is the largest
expected interval length that $\pi$ can attain
in~\eqref{eq:lp} subject to $\E_\pi\widetilde w(I)\le t_n$.
By~\eqref{eq:new},
$\widetilde w(I)=(1-\rho_n)w(I)+n\rho_n u(I)$, where
$u(I)=\sum_{k\in I}u_k$. Increasing $u(I)$ limits
how often $\pi$ can select $I$. We therefore measure
the total replacement weight $n\rho_n$ in units of
$t_n=\epsilon_n/h$ and define the
\emph{normalized replacement budget}
\begin{equation}\label{eq:tau}
 \tau_n=\frac{n\rho_n}{t_n}
       =\frac{n\rho_n h}{\epsilon_n}.
\end{equation}
For example, if $\tau_n=2$, directing all replacements
to $I$ gives $\widetilde w(I)\ge2t_n$, so $\pi$ can select
$I$ with probability at most $1/2$.

Now assume~\eqref{eq:budget}. For each original query,
we draw $p\sim\mu$ and reveal each nontarget symbol
independently at rate $p$, as in~\eqref{eq:bin}. We may
choose any replacement distribution $u$.

By Corollary~\ref{cor:rates}, the limiting redundancy
fraction before replacement is $g_1$. If $\tau_n\to m$
for a positive integer $m$, optimal replacement gives
the average of the $m$ largest gap lengths.

\begin{theorem}[Optimal replacement]\label{thm:design}
Under~\eqref{eq:bin}--\eqref{eq:budget}, if
$\tau_n\to\tau\in[0,\infty]$, then
\begin{equation}\label{eq:opt}
 \lim_{n\to\infty}\frac{\G^\star}{nh}=F(\tau),
\end{equation}
where $F(0)=g_1$, $F(\infty)=0$, and for
$0<\tau<\infty$, with $m=\lfloor\tau\rfloor$,
\begin{equation}\label{eq:top}
 F(\tau)=\frac{\sum_{j=1}^m g_j+(\tau-m)g_{m+1}}{\tau}.
\end{equation}
\end{theorem}

For $\tau\le1$, no allocation improves the limiting
redundancy fraction. For $0<\tau<\infty$, let
$z=g_{m+1}$. We can rewrite~\eqref{eq:top} as
\[
 F(\tau)=z+\frac{S(z)}{\tau},\qquad
 S(z)=\sum_j(g_j-z)_+.
\]
Thus, each gap contributes to $F(\tau)-z$ in
proportion to how much its length exceeds $z$.

An asymptotically optimal strategy allocates replacement
queries in the same proportions. Specifically, when
$S(z)>0$, for each replacement query, we first choose
gap $j$ with probability
\begin{equation}\label{eq:alloc}
 \beta_j=\frac{(g_j-z)_+}{S(z)}.
\end{equation}
We then draw $x$ uniformly from the selected gap and
reveal $\lfloor nx\rfloor$ symbols.

If $S(z)=0$ or $\tau=0$, any allocation suffices.
For $\tau=\infty$, sampling visible lengths uniformly
suffices.

\begin{proof}[Proof sketch]
By Theorem~\ref{thm:budget}, it suffices to bound
$\inf_u\U(\widetilde w,t_n)/n$. First suppose
$0<\tau<\infty$, so $\rho_n\to0$.

\emph{Lower bound.}
Fix $\eta>0$ and $0<\delta<1$. For $j\le m+1$ with
$g_j>0$, take a closed interval of length at least
$g_j-\eta$ strictly inside gap $j$. As in the proof of
Corollary~\ref{cor:rates}, the corresponding intervals
$I_j$ of visible lengths have $w(I_j)=o(t_n)$.

Give the first $m$ intervals probability $1/\tau$ each
and the next the remainder, using the empty interval
for missing gaps. Scale these probabilities by $1-\delta$
and put the unused mass on the empty interval.
Disjointness gives $\sum_j u(I_j)\le1$ for every $u$, so
$\E_\pi\widetilde w(I)/t_n\le o(1)+(1-\delta)\tau_n/\tau<1$
eventually. The limiting mean length divided by $n$ is
at least $(1-\delta)(F(\tau)-\eta)$.
Let $\delta,\eta\downarrow0$.

\emph{Upper bound.}
For $S(z)>0$, use~\eqref{eq:alloc}. Take a subsequence
attaining the limsup, with probabilities and normalized
endpoints converging as in the proof of
Corollary~\ref{cor:rates}.
Since $\rho_n\to0$, each interval of positive limiting
probability has original weight $O(t_n)$. Any such
interval of positive limiting length $\ell$ thus lies,
in the limit, in the closure of one gap $j$. Its limiting
replacement probability $a=\beta_j\ell/g_j$ satisfies
$S(z)a=(g_j-z)_+\ell/g_j\ge\ell-z$.
Averaging and using $\E_\pi u(I)\le1/\tau_n$ gives
the upper bound $z+S(z)/\tau=F(\tau)$.

If $S(z)=0$, the retained test gives the upper bound
$g_1=F(\tau)$. For $\tau=0$, the replacement weight
is $o(t_n)$, leaving the limit $g_1$ unchanged.
For $\tau=\infty$, uniform replacement gives
$\U(\widetilde w,t_n)/n\le1/\tau_n\to0$.
Appendix~\ref{app:rates} proves this theorem
and Corollary~\ref{cor:uniform}.
\end{proof}

For comparison, we draw the visible length uniformly
from $\{0,\ldots,n-1\}$ for each replacement query.

\begin{corollary}[Uniform replacement]\label{cor:uniform}
Under the assumptions of Theorem~\ref{thm:design},
$u_k=1/n$ gives a limiting redundancy fraction of
$\min\{g_1,1/\tau\}$, with $1/0=\infty$ and $1/\infty=0$.
\end{corollary}

\begin{figure}[!ht]
\centering
\input{figure-review-v2/gaps.tex}
\caption{Limiting redundancy in bits per symbol. Dots mark
equally likely original rates. In rows~2 and~3, the targeted
rule attains the optimal limit by drawing $x$ uniformly from
the thick segment and revealing $\lfloor nx\rfloor$ symbols.}
\label{fig:gaps}
\end{figure}
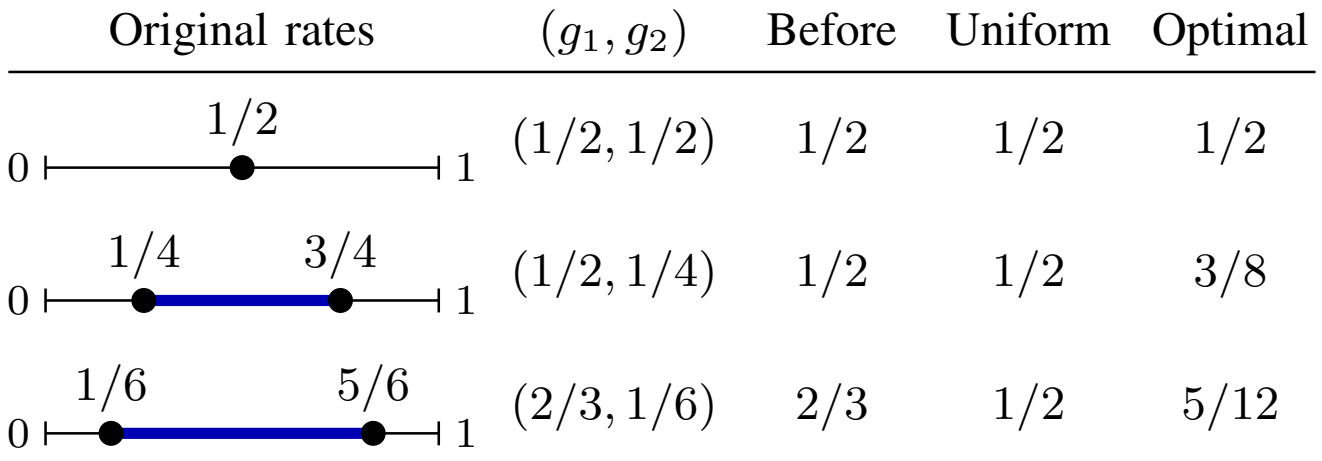

Fig.~\ref{fig:gaps} compares uniform and optimal replacement
for binary records with $\epsilon_n=1$ bit and $\rho_n=2/n$.
Here $\tau_n=2$, so optimal replacement saves $(g_1-g_2)/2$
bits per symbol in the limit relative to the original
test (Theorem~\ref{thm:design}).

In rows~1 and~2, uniform replacement leaves the limit
at $1/2$ bit per symbol. No allocation lowers this limit
in row~1 because the gaps are equal. Compared with uniform
replacement, targeting the middle gap saves $1/8$ bit per
symbol in row~2 and $1/12$ in row~3.

Table~\ref{tab:finite} shows how much of the $1/8$-bit
gain in row~2 of Fig.~\ref{fig:gaps} we can guarantee at
finite $n$. For $4\mid n$, the targeted rule samples $k$
uniformly from $\{n/4,\ldots,3n/4-1\}$. We solve
\eqref{eq:lp} for each rule and apply~\eqref{eq:sandwich},
rounding the endpoints outward.

\begin{table}[!ht]
\centering
\caption{Minimax redundancy bounds in bits per symbol for rates $1/4$ and $3/4$}
\label{tab:finite}
\begin{tabular*}{\columnwidth}{@{\extracolsep{\fill}}lccc@{}}
\hline
$n$ & $4096$ & $16384$ & $65536$ \\ \hline
Uniform
 & $[0.414,0.445]$ & $[0.460,0.470]$ & $[0.480,0.484]$ \\
Targeted
 & $[0.313,0.344]$ & $[0.349,0.358]$ & $[0.363,0.366]$ \\
\hline
\end{tabular*}
\end{table}

At all three lengths, the upper bound for targeting
is below the lower bound for uniform replacement.
At $n=16384$, targeting saves at least
$0.460-0.358=0.102$ bit per symbol.

\section{Conclusion}
When long intervals of visible lengths are rarely
tested, excess log loss per record can vanish while
minimax redundancy per symbol stays positive.
Uniform sampling of visible lengths is optimal when
we design the entire test. With only some queries
to replace, targeting these intervals can outperform
uniform replacement even at finite $n$.

\section*{Acknowledgment}
The authors used ChatGPT to assist with manuscript preparation and the development of mathematical arguments in Section~\ref{main}. The authors independently verified all proofs and take full responsibility for the correctness and originality of the results.

\bibliographystyle{IEEEtran}
\bibliography{references}
\ifnum\fullversion=1\relax
  \clearpage
  \input{appendices.tex}

\fi
\end{document}

%% file: figure-review-v2/queue.tex
\begingroup
\definecolor{JCFocus}{rgb}{0,0,0.7}%
\begin{tikzpicture}[
  x=35.5pt,y=35pt,draw=black,text=black,line width=.48pt,
  font={\normalfont\fontsize{9}{10}\selectfont\spaceskip=.35em\relax},
  every node/.style={inner sep=0pt,outer sep=0pt},
  jc unit/.style={circle,draw=black,fill=white,minimum size=15.3pt,
                  outer sep=auto,text height=5.8pt,text depth=0pt},
  jc ring/.style={jc unit,draw=JCFocus,line width=1pt},
  jc path/.style={-stealth,shorten >=.65pt},
  jc followed/.style={jc path,draw=JCFocus,line width=1.2pt},
  jc surplus/.style={jc path,line width=.45pt,dash pattern=on 2.1pt off 1.55pt},
  jc note/.style={font={\normalfont\fontsize{8}{9}\selectfont\spaceskip=.35em\relax}}
]
  \node[anchor=east] at (-.46, 1) {Enter at $j$};
  \node[anchor=east] at (-.46, 0) {Exit at $k$};
  \node[anchor=east] at (-.46,-1) {Use at $\ell$};
  \node[jc ring] (jcE0) at (0,1) {$0$};
  \foreach \i in {1,2,3,4}
    \node[jc unit] (jcE\i) at (\i,1) {$\i$};
  \node[jc ring] (jcX1) at (1,0) {$1$};
  \node[jc unit] (jcX4) at (4,0) {$4$};
  \foreach \i in {0,1,3,4}
    \node[jc unit] (jcT\i) at (\i,-1) {$\i$};
  \node[jc ring] (jcT2) at (2,-1) {$2$};

  \draw[jc followed] (jcE0) -- (jcX1);
  \draw[jc followed] (jcX1) -- (jcT2);
  \draw[jc path] (jcE1) -- (jcX1);
  \draw[jc path] (jcX1.-14) to[out=-14,in=142] (jcT3.142);
  \draw[jc path] (jcE2.-38) to[out=-38,in=166] (jcX4.166);
  \draw[jc path] (jcX4) -- (jcT4);
  \draw[jc surplus] (jcE3) -- (jcX4.132);
  \draw[jc surplus] (jcE4) -- (jcX4);
  \draw[jc surplus] (jcX4.east) -- ++(12pt,0)
    node[jc note,right=2pt] {2 unused};

  \node[jc note] (jcU) at (.24,-.4) {uniform predictions};
  \draw[jc path] ([xshift=3pt,yshift=-2pt]jcU.south) -- (jcT0);
  \draw[jc path] ([xshift=14pt,yshift=-2pt]jcU.south) -- (jcT1);
\end{tikzpicture}%
\endgroup%

%% file: figure-review-v2/gaps.tex
\begingroup
\definecolor{JCFocus}{rgb}{0,0,0.7}%
\begin{tikzpicture}[
  x=1pt,y=1pt,draw=black,text=black,line width=.48pt,
  font=\normalfont\fontsize{9}{10}\selectfont,
  every node/.style={inner sep=0pt,outer sep=0pt},
  jc endpoint/.style={font=\normalfont\fontsize{8}{9}\selectfont},
  jc gap/.style={draw=JCFocus,line width=2.1pt,line cap=butt}
]
  \node[anchor=base] at (44,5) {Original rates};
  \node[anchor=base] at (114,5) {$(g_1,g_2)$};
  \node[anchor=base] at (155,5) {Before};
  \node[anchor=base] at (192,5) {Uniform};
  \node[anchor=base] at (230,5) {Optimal};
  \draw (0,0) -- (246,0);

  \begin{scope}[shift={(7pt,0pt)},x=74pt]
    \foreach \y in {-18,-43,-68}{
      \draw (0,\y) -- (1,\y);
      \foreach \p in {0,1}
        \draw (\p,\y) ++(0,-2.25pt) -- ++(0,4.5pt);
      \node[jc endpoint,left=3pt]  at (0,\y) {$0$};
      \node[jc endpoint,right=3pt] at (1,\y) {$1$};
    }
    \draw[jc gap] ({1/4},-43) -- ({3/4},-43);
    \draw[jc gap] ({1/6},-68) -- ({5/6},-68);
    \foreach \a/\b/\y in {1/2/-18,1/4/-43,3/4/-43,1/6/-68,5/6/-68}{
      \fill[black] ({\a/\b},\y) circle[radius=2.35pt];
      \node[above=4.1pt] at ({\a/\b},\y) {$\a/\b$};
    }
  \end{scope}

  \foreach \y/\firstgap/\secondgap/\optimum in
    {-13/{1/2}/{1/2}/{1/2},-38/{1/2}/{1/4}/{3/8},-63/{2/3}/{1/6}/{5/12}}{
    \node at (114,\y) {$(\firstgap,\secondgap)$};
    \node at (155,\y) {$\firstgap$};
    \node at (192,\y) {$1/2$};
    \node at (230,\y) {$\optimum$};
  }
\end{tikzpicture}%
\endgroup%

%% file: appendices.tex
% !TeX root = paper.tex
\appendices
\section{Conversion at Finite Length}\label{app:finite}

Encoding in a uniformly random order uses each visible
length once and gives the query distribution
in~\eqref{eq:layer} at each step. This relates coding
redundancy to the sum of the excess losses over all
visible lengths.

The test $w$ may give some lengths little or no weight.
When $\ell$ symbols are visible, we can average predictions
over subsets of $k\le\ell$ visible positions. The next
lemma quantifies the effect of averaging over orders
and over subsets.

\begin{lemma}[Averaging over orders and subsets]
\label{lem:order}
Let $d_k=\E_{i,S}H_P(X_i\mid X_S)$, where $(i,S)$ is
uniform over queries with $|S|=k$. Then
$h\ge d_0\ge\cdots\ge d_{n-1}\ge0$ and
$\sum_k d_k=H_P(X)$.

For any prediction table $g$, let $Q_g$ be the uniform
mixture of the joint laws obtained by multiplying the
successive predictions of $g$ in each order. Then
\begin{equation}\label{eq:chain}
 D(P\|Q_g)\le\sum_{k=0}^{n-1}r_k(P,g).
\end{equation}

For $k\le\ell$ and $|T|=\ell$, define
\[
 g^{(k)}_{i,T}(\cdot\mid x_T)=
 \binom{\ell}{k}^{-1}
 \sum_{\substack{S\subseteq T\\ |S|=k}}
 f_{i,S}(\cdot\mid x_S).
\]
Its expected log loss satisfies
\[
 d_\ell+r_\ell(P,g^{(k)})\le d_k+r_k(P,f).
\]
\end{lemma}

\begin{proof}
Fix a target $i$ and reveal the other symbols in a
uniformly random order. The first $k$ positions form a
uniform $k$-subset. Since conditioning on one more symbol
cannot increase conditional entropy, averaging over the
order and $i$ gives $d_{k+1}\le d_k$.

In a uniformly random order $\sigma$ of all $n$ positions,
the target at step $k+1$ and its predecessors form a
uniform query at visible length $k$. Averaging the entropy
chain rule over orders gives $\sum_k d_k=H_P(X)$.

The product $Q_{g,\sigma}$ of successive predictions
in order $\sigma$ defines a joint law since each factor
sums to one over the next symbol. This holds even for
inconsistent predictions. The KL chain rule gives
\[
 \E_\sigma D(P\|Q_{g,\sigma})=\sum_k r_k(P,g).
\]
Convexity in the second argument gives~\eqref{eq:chain}
since $Q_g=\E_\sigma Q_{g,\sigma}$.

Finally, by convexity of $-\log$, the log loss of
$g^{(k)}$ is at most the average loss over the subsets.
For fixed $i$, a uniform $k$-subset of a uniform
$\ell$-subset is uniform among all $k$-subsets avoiding
$i$. Averaging over the query and the record thus gives
the bound $d_k+r_k(P,f)$.
\end{proof}

In Theorem~\ref{thm:finite}, we use subset averages to
convert predictions evaluated under $w$ to predictions
for the target weights $v$. For unit target weights,
averaging over orders then gives a joint code.

\begin{proof}[Proof of Theorem~\ref{thm:finite}]
\emph{Construction and upper bound.}
Write $r_k=r_k(P,f)$. For $j\le k\le\ell$,
Lemma~\ref{lem:order} gives
\[
 d_\ell+r_\ell(P,g^{(k)})\le d_k+r_k\le d_j+r_k.
\]
A prediction based on $k$ symbols can thus serve length
$\ell$, with its entropy term bounded by $d_j$. Since
we subtract $\sum_j v_jd_j$ from the weighted log loss,
it suffices to give each $d_j$ weight at most $v_j$
and each $r_k$ weight at most $Cw_k$.

To pair these terms, start with an empty queue. At
step $k$, add weight $v_k$ at the back and remove as
much as possible from the front, up to $Cw_k$. Split
pieces as needed and label each removed piece by its
entry and exit steps $(j,k)$. This pairs $d_j$ with
$r_k$ and ensures $j\le k$.

Starting from $B_{-1}=0$, the weight left after step
$k$ is $B_k=(B_{k-1}+v_k-Cw_k)_+$. Expanding gives
\[
 B_k=\max_{0\le a\le k+1}\sum_{j=a}^k(v_j-Cw_j).
\]
The empty sum is zero. Maximizing over $k$ gives
$\max_k B_k=M_C$ by~\eqref{eq:shortfall}.

We still need $k\le\ell$ for each piece used at
length $\ell$. In order of increasing $\ell$, use
uniform predictions for the first $M_C$ units of target
weight, then assign pieces in order of removal,
discarding any surplus.

To see why this works, let $V_\ell=\sum_{j=0}^\ell v_j$.
Through length $\ell$, we need $(V_\ell-M_C)_+$ units
from the queue, and $V_\ell-B_\ell$ have already left.
Since $B_\ell\le M_C$,
\[
 (V_\ell-M_C)_+\le V_\ell-B_\ell.
\]
Thus every piece used at length $\ell$ has left by
step $\ell$.

Let $a_{jk\ell}$ be the weight of pieces labeled $(j,k)$
assigned to length $\ell$. These weights vanish unless
$j\le k\le\ell$. By construction,
\begin{gather*}
 \sum_{k,\ell}a_{jk\ell}\le v_j,\qquad
 \sum_{j,\ell}a_{jk\ell}\le Cw_k,\\
 \sum_{j,k}a_{jk\ell}\le v_\ell,\qquad
 \sum_{j,k,\ell}a_{jk\ell}=V_{n-1}-M_C.
\end{gather*}

For $v_\ell>0$, mix the predictions $g^{(k)}$ at length
$\ell$ with weights $(\sum_j a_{jk\ell})/v_\ell$, using
the uniform law for the remaining probability. For
$v_\ell=0$, use the uniform law. The weights depend only
on $v,w,C$, so the resulting table $g$ is a measurable
function of $f$ that does not depend on $P$.

Each uniform prediction costs $h$ bits. By convexity
of $-\log$ and the bounds above,
\begin{align*}
 &R_v(P,g)+\sum_\ell v_\ell d_\ell\\
 &\quad\le hM_C+\sum_{j,k,\ell}a_{jk\ell}(d_j+r_k)\\
 &\quad\le hM_C+\sum_jv_jd_j+CR_w(P,f).
\end{align*}
We omit zero-weight terms, including those with infinite
loss. Canceling the entropy terms gives~\eqref{eq:conversion}.
For $v_k=1$ at every length, taking $\Phi(f)=Q_g$
in~\eqref{eq:chain} gives the coding bound.

\emph{Sharpness.}
Assume $q\ge n$ is a prime power. If $M_C=0$, a perfectly
predicted source rules out a negative additive term.
Otherwise, let $I=[a,b)$ attain the maximum
in~\eqref{eq:shortfall}. We construct sources that share
one prediction table and incur excess loss $h$ exactly
at the lengths in $I$.

Identify $\cX$ with the field of $q$ elements. Fix $n$
distinct field points and let $A_d$ be the Reed--Solomon
code obtained by evaluating polynomials of degree less
than $d$ at these points, with $A_0=\{0\}$. Under the
uniform law on any translate of $A_d$, the values at
any $d$ positions are jointly uniform and determine
the record by interpolation. Thus the target is uniform
given $k<d$ visible symbols and determined by any
$k\ge d$ visible symbols.

For the nested codes $A_a\subseteq A_b$, let $Z$ select
a coset of $A_a$ in $A_b$ uniformly and let $P_z$ be
uniform on coset $z$. Their mixture $Q=\E_Z P_Z$ is
uniform on $A_b$. Use the same table $f$ of conditionals
of $Q$ for every source, including the same entries on
events of zero $Q$-probability.

For $k<a$, both $P_z$ and $Q$ predict uniformly.
For $a\le k<b$, the visible symbols determine the target
under $P_z$ while $Q$ predicts uniformly. For $k\ge b$,
both determine the same target on observations from
$P_z$. This proves~\eqref{eq:profile}, so
$R_w(P_z,f)=hw(I)$ for every $z$.

Since the input table is common to all sources, so is
the output table $g$. Splitting the log ratio in each
conditional divergence at the conditional law of $Q$
gives
\[
 \E_Z R_v(P_Z,g)=hv(I)+R_v(Q,g)\ge hv(I).
\]
Indeed, the first term is the mean loss against $f$,
and the remaining log ratio averages under $Q$.
The additive term must therefore be at least
$h[v(I)-Cw(I)]=hM_C$.

For joint coding, set $v_k=1$ for all $k$. For any
finite prior on sources with mixture $Q$, splitting
the log ratio at $Q(X)$ gives~\eqref{eq:mixture}.
Here $X$ determines the coset, so every common output
$\widehat Q$ satisfies
\[
 \E_Z D(P_Z\|\widehat Q)\ge I(Z;X)=H(Z)=(b-a)h.
\]
The additive term is therefore at least
$h[|I|-Cw(I)]=hM_C$. Conditioning on independent
randomness gives both lower bounds for randomized
rules evaluated in expectation.
\end{proof}

A separate loss bound at each tested length lets us
choose predictions without a queue.

\begin{proof}[Direct proof of Corollary~\ref{cor:gap}]
Use uniform predictions for the first $L$ symbols.
For each $\ell\ge L$, choose the largest tested length
$k_\ell\le\ell$. Since at most $L$ consecutive lengths
are untested, $\ell-L\le k_\ell\le\ell$.
Using $g^{(k_\ell)}$ at length $\ell$ therefore gives
expected log loss at most
$d_{k_\ell}+r_{k_\ell}(P,f)\le d_{\ell-L}+e$.
For the resulting table $g$, Lemma~\ref{lem:order} gives
\begin{align*}
 D(P\|Q_g)
 &\le Lh+\sum_{\ell=L}^{n-1}(d_{\ell-L}+e)-H_P(X)\\
 &\le Lh+(n-L)e,
\end{align*}
where the last step uses $\sum_k d_k=H_P(X)$.

For sharpness at $e=0$, let $q\ge n$ be a prime power.
Apply the coset construction to a longest untested
interval. By~\eqref{eq:profile}, all losses on $K$
vanish, while~\eqref{eq:mixture} gives redundancy at
least $Lh$ for some source.
\end{proof}

For $b$ tested lengths, the $b+1$ runs of untested
lengths, including the end runs, total $n-b$. Making
the runs differ in length by at most one minimizes $L$ at
$\lceil(n-b)/(b+1)\rceil=\lfloor n/(b+1)\rfloor$.

For small alphabets, $L$ alone need not determine the
redundancy at zero loss. Consider binary records of
length three. If we test only length one, a common
table that copies the visible symbol is exact for both
point masses at $000$ and $111$. Giving these sources
equal probability in~\eqref{eq:mixture} yields a lower
bound of one bit, matching~\eqref{eq:gap}. Testing
lengths zero and two also gives $L=1$, but exact
predictions now determine the source.

\begin{proposition}[A binary exception]\label{prop:binary}
Let $n=3$, $q=2$, and let $w$ be a test with
$K=\{0,2\}$. Then $\G(w,0)=0$ although $L=1$.
Moreover, $\G(w,\epsilon)\to0$ as $\epsilon\downarrow0$,
whereas $\U(w,\epsilon)\ge1$ for all $\epsilon\ge0$.
\end{proposition}

\begin{proof}
Suppose two distinct sources $P,Q$ have zero loss
against the same table $f$. Let $\Delta=P-Q$ and draw
$U,V$ independently from the normalized positive and
negative parts of $\Delta$, respectively. We use each
tested length to bound the number of coordinates on
which $U$ and $V$ agree.

At length zero, $P$ and $Q$ must have the same
one-coordinate marginals. The same holds for the
positive and negative parts of $\Delta$. Thus with
$p_i=\Pr(U_i=1)=\Pr(V_i=1)$,
\[
 \Pr(U_i=V_i)=p_i^2+(1-p_i)^2\ge 1/2.
\]
The expected number of agreements is at least $3/2$.

Yet testing length two forces $U$ and $V$ to agree
in at most one coordinate. Fix two positions $S$ and
let $i$ be the remaining position. For each $x\in\cX^3$,
\[
 \Delta(x)=(P_S(x_S)-Q_S(x_S))f_{i,S}(x_i\mid x_S).
\]
This holds even if one marginal probability is zero.
Thus $\Delta$ cannot take opposite signs on two records
agreeing on $S$. Since $\Delta(U)>0$ and $\Delta(V)<0$
almost surely, this contradicts the expected count above.

At small loss, sources sharing a table must be close.
Let $\mathcal P(f,\epsilon)$ be the set of sources $P$
with $R_w(P,f)\le\epsilon$. Each conditional divergence
averaged over $X_S$ equals $D(P_{S\cup\{i\}}\|P_S f_{i,S})$,
so lower semicontinuity of KL divergence makes the set
of feasible triples $(f,\epsilon,P)$ closed.

Let $\delta_\epsilon$ be the supremum over $f$ of the
$\ell_1$ diameters of the nonempty sets
$\mathcal P(f,\epsilon)$. Uniqueness gives $\delta_0=0$,
and $\delta_\epsilon\to0$ as $\epsilon\downarrow0$.
Otherwise, some feasible pairs would stay a positive
distance apart as the loss vanishes. By compactness
and closedness, a subsequence would yield two distinct
sources with zero loss against the same table.

For a common code, set
$m_x(f)=\max_{P\in\mathcal P(f,\epsilon)}P(x)$, or zero
for an empty set. For fixed $\epsilon$, compactness and
the closed graph make each $m_x$ upper semicontinuous.
Normalize the $m_x$ to obtain $\widehat Q$, using the
uniform law if their sum is zero. This defines a
measurable converter.

For any feasible $P$, we have
$P(x)\le m_x(f)\le P(x)+\delta_\epsilon$. Hence
\[
 D(P\|\widehat Q)
 \le\log\sum_x m_x(f)
 \le\log(1+8\delta_\epsilon).
\]
This proves both claims about $\G$. The interval
$[1,2)$ has weight zero and length one, so
$\U(w,\epsilon)\ge1$ by~\eqref{eq:lp}. Thus the interval
bound need not be exact even for small positive loss.
\end{proof}

\section{The Interval Program and Its Coding Converse}
\label{app:budget}

Proposition~\ref{prop:binary} shows that the interval
bound can exceed the minimax redundancy. We now prove
Theorem~\ref{thm:budget}, which bounds this gap for
every test $w$ and alphabet size $q$. Throughout this
appendix, let $t=\epsilon/h>0$.

Optimizing the bound in Theorem~\ref{thm:finite} over
$C$ gives $\G(w,\epsilon)\le h\U(w,t)$. For a lower
bound, consider a finite family of sources $P_z$ that
all satisfy~\eqref{eq:source} with the same table $f$.
A converter must use the same code for all of them.

Let $Z$ select the source and draw $X$ from $P_z$
given $Z=z$. By~\eqref{eq:mixture}, any common code
has average redundancy at least $I(Z;X)$. We seek a
family for which $X$ reveals nearly $h\U(w,t)$ bits
about $Z$.

\subsection{Why Random Intervals Arise}

We first express $I(Z;X)$ and the minimum mean excess
loss in terms of the expected length and weight of
a single random interval.

Let $Q=\E_Z P_Z$, write $d_k(P)$ for the conditional
entropy in Lemma~\ref{lem:order} under $P$, and set
$\bar d_k=\E_Z d_k(P_Z)$. Averaged over queries with
$|S|=k$, the information that the target reveals about
$Z$ given the visible symbols is
\[
 \Delta_k=\E_{i,S}I(Z;X_i\mid X_S)
          =d_k(Q)-\bar d_k.
\]
Splitting the log ratio in~\eqref{eq:layer} at the
conditional law of $Q$ and averaging as in
Appendix~\ref{app:finite} gives
\[
 \E_Z r_k(P_Z,f)=\Delta_k+r_k(Q,f).
\]
Thus the conditionals of $Q$ minimize the mean excess
loss at every length $k$, with minimum $\Delta_k$.

To see why an interval arises, recall from
Lemma~\ref{lem:order} that $d_k(Q)$ and $\bar d_k$ are
both nonincreasing in $k$. Since $\Delta_k\ge0$, we
have $0\le\bar d_k\le d_k(Q)\le h$. Draw $u$ uniformly
from $[0,h]$ and define
\[
 I_u=\{k:\bar d_k<u\le d_k(Q)\}.
\]
The first inequality selects a suffix of the visible
lengths and the second selects a prefix. Their
intersection is an interval, possibly empty, with
$\Pr(k\in I_u)=\Delta_k/h$.

The loss constraint and the entropy chain rule give
\begin{align*}
 h\E w(I_u)&=\sum_k w_k\Delta_k
 \le\E_Z R_w(P_Z,f)\le ht,\\
 h\E|I_u|&=\sum_k\Delta_k=I(Z;X).
\end{align*}
Thus $I_u$ is feasible in~\eqref{eq:lp} and
$I(Z;X)\le h\U(w,t)$. Related intervals arise from
projections of symmetric entropy rays~\cite[Th.~5]{chenyeung}
and increments of ramp access functions~\cite{farras2017}.

To approach this bound, we reverse the argument and
construct sources from an optimal distribution over
intervals. The following lemma shows that we need
at most two intervals.

\begin{lemma}[Two intervals suffice]\label{lem:lp}
The maximum in~\eqref{eq:lp} is attained by a distribution
supported on at most two intervals. For unit target
weights $v_k=1$, its value is
\[
 \U(w,t)=\min_{C\ge0}\{Ct+M_C\}.
\]
\end{lemma}

\begin{proof}
The feasible set is a compact polytope containing the
law concentrated on the empty interval. Hence the
linear objective attains its maximum at an extreme
point. If three probabilities are positive, there is
a nonzero direction preserving their sum and the
expected weight. Small perturbations in either direction
remain feasible, so the point cannot be extreme.

The dual minimizes $Ct+B$ over $C\ge0$ and $B$ subject
to $B+Cw(I)\ge |I|$ for every interval $I$. For fixed
$C$, the smallest feasible $B$ is $M_C$
by~\eqref{eq:shortfall}. Strong duality gives the result.
\end{proof}

\subsection{Constructing Sources from Intervals}

An optimal distribution in~\eqref{eq:lp} may assign
positive probability to an interval with $w(I)>t$.
Using a separate source for each interval could thus
violate the loss constraint for some sources. Instead,
we mix the intervals \emph{within each source}, using
the same probabilities for all sources.

For each interval $I_j=[a_j,b_j)$, partition a codebook
of distinct records into bins. Each source specifies
one bin per codebook. Given the codebook index,
the record identifies its bin. We want the bin index to carry
nearly $h|I_j|$ bits about the source yet help predict
the target mainly at lengths in $I_j$.

For $k<a_j$, the bin must be large enough to keep the
target nearly uniform even when the bin is known.
For $k\ge b_j$, the codebook must be small enough that
the visible symbols usually identify the record even
when the bin is unknown. We allow a margin of $d$
symbols at each endpoint to achieve both properties.

Take at most two intervals with $|I_j|>2d$, where $d$
is an integer satisfying $dh\ge6$. For each $j$,
independently draw an ordered list of $q^{b_j-d}$
records uniformly without replacement from $\cX^n$.
Divide the list into consecutive bins of size $q^{a_j+d}$.
This leaves $q^{|I_j|-2d}$ bins, so a uniform bin index
carries $(|I_j|-2d)h$ bits. Write $\mathcal C$ for the
collection of codebooks.

For fixed codebooks, let $Z=(Z_j)_j$ select one bin
uniformly and independently in each codebook. To sample
from $P_z$, choose a branch $J$ independently of $Z$.
With probability $\lambda_j$, take branch $j\ne0$ and
draw $X$ uniformly from bin $z_j$ in codebook $j$.
With the remaining probability $1-\sum_j\lambda_j$,
take branch zero and draw $X$ uniformly from $\cX^n$.

Averaging over $Z$ makes $X$ uniform within the chosen
codebook. We use the conditionals of $Q=\E_Z P_Z$ as
the common table $f$ for every source and branch.

\begin{lemma}[Realizing interval costs]\label{lem:books}
For the construction above and every visible length $k$,
\begin{equation}\label{eq:bookcost}
 \frac{\E_{\mathcal C,Z}r_k(P_Z,f)}{h}
 \le \sum_j\lambda_j\one\{k\in I_j\}
       +(2dh+6)2^{-dh}.
\end{equation}
For fixed codebooks, on branch $J=j\ne0$, the record
$X$ and the branch index $j$ determine $Z_j$.
\end{lemma}

\begin{proof}
The last claim follows because each record occurs at
most once in a given codebook. To bound the loss, fix
a query $(i,S)$ with $|S|=k$. Since $f$
gives the conditionals of the mixture, the excess loss
averaged over codebooks and sources is
\begin{align*}
 I(Z;X_i\mid X_S,\mathcal C)
 &=H(X_i\mid X_S,\mathcal C)\\
 &\quad-H(X_i\mid X_S,Z,\mathcal C).
\end{align*}

We bound the two entropies separately. Let
\[
 \mathcal E=\{0\}\cup\{j:k<a_j\},\qquad
 \mathcal L=\{j:k\ge b_j\}.
\]
The remaining branches have $k\in I_j$. On branches in
$\mathcal E$, the target is hard to predict even given
$Z$. On branches in $\mathcal L$, the visible symbols
usually suffice to predict it without $Z$.

Consider first the uncertainty that remains even
when $Z$ is known.
For $j\in\mathcal E\setminus\{0\}$, fix a bin in
codebook $j$. Let $P'$ be the empirical law of its
records projected onto $S\cup\{i\}$. There are
$M=q^{k+1}$ possible projections and $N=q^{a_j+d}$
records in the bin.

To bound the deviation from uniformity, consider two
independent draws from the bin. They select the same
entry with probability $1/N$. For distinct entries,
the probability of matching projections, averaged over
the random codebook, is
\[
 \frac{q^{n-k-1}-1}{q^n-1}\le\frac1M.
\]
Hence $\E_{\mathcal C}\sum_x P'(x)^2\le 1/N+1/M$.
Applying Jensen's inequality first to a draw from $P'$
and then to the codebooks gives
\begin{align*}
 \E_{\mathcal C}D(P'\|\mathrm{Unif})
 &\le\log\Big(M\E_{\mathcal C}\sum_x P'(x)^2\Big)\\
 &\le\log(1+M/N)\le 2q^{-d},
\end{align*}
where $\mathrm{Unif}$ is uniform on the $M$ projections.
The last inequality uses $k+1\le a_j$.

By the KL chain rule, this divergence bounds the
shortfall of the target's conditional entropy from $h$
in the bin. Branch zero contributes exactly $h$, and
we use nonnegativity for all branches outside $\mathcal E$.
Conditioning further on $J$ thus gives
\begin{equation}\label{eq:short}
\begin{aligned}
 H(X_i\mid X_S,Z,\mathcal C)
 &\ge H(X_i\mid X_S,Z,\mathcal C,J)\\
 &\ge h\Pr(J\in\mathcal E)-2q^{-d}.
\end{aligned}
\end{equation}

To bound the uncertainty without $Z$, we must also
account for the unknown branch $J$. Let $Y=X_i$ if
$J\in\mathcal L$ and $Y=*$ otherwise, where $*$ is a
new symbol. To estimate $Y$ given $X_S$ and $\mathcal C$,
search the codebooks in $\mathcal L$ in a fixed order.
Return the target symbol of the first record matching
$X_S$, or $*$ if none matches. This decoder serves only
to bound the entropy. We still use $f$ for prediction.

If $J\in\mathcal L$, the sampled record itself matches.
Any other entry in its codebook matches with probability
$(q^{n-k}-1)/(q^n-1)\le q^{-k}$ over the random codebook.
By independence, each entry in another codebook matches
with probability $q^{-k}$. If $J\notin\mathcal L$, this
holds for every candidate.

Each searched codebook contains at most $q^{k-d}$
records. With at most two such codebooks, the union
bound gives an error probability at most $p=2q^{-d}$.
Since $Y$ takes $q+1$ values and $p\le1/2$, Fano's
inequality gives
\[
 H(Y\mid X_S,\mathcal C)\le H_2(p)+ph,
\]
where $H_2$ denotes binary entropy. Knowing $Y$ leaves
at most $h$ bits of uncertainty about $X_i$ when $Y=*$
and none otherwise. Hence
\begin{equation}\label{eq:long}
 H(X_i\mid X_S,\mathcal C)
 \le H_2(p)+ph+h\Pr(Y=*).
\end{equation}

The terms involving $\mathcal E$ cancel because
$Y=*$ exactly on branches in $\mathcal E$ and those
with $k\in I_j$. Thus
\[
 \Pr(Y=*)-\Pr(J\in\mathcal E)
 =\sum_j\lambda_j\one\{k\in I_j\}.
\]
Subtracting~\eqref{eq:short} from~\eqref{eq:long} and
dividing by $h$ leaves this sum and an error of at most
\[
 \frac{H_2(p)+ph+2q^{-d}}{h}
 \le (2dh+6)2^{-dh},
\]
using $H_2(p)\le p\log(1/p)+2p$ and $h\ge1$.
Averaging over queries with $|S|=k$ gives~\eqref{eq:bookcost}.
\end{proof}

\subsection{From Average Loss to a Bound for Each Source}

Lemma~\ref{lem:books} bounds the mean loss over codebooks
and sources. To obtain a bound for each source, we keep
the mean below $\epsilon$, fix the codebooks, and discard
sources that exceed the tolerance.

\begin{proof}[Proof of Theorem~\ref{thm:budget}]
Taking unit target weights in Theorem~\ref{thm:finite}
and optimizing over $C$ using Lemma~\ref{lem:lp} gives
\[
 \G(w,\epsilon)\le h\min_{C\ge0}(Ct+M_C)=h\U(w,t).
\]

For the lower bound, take an optimal law from
Lemma~\ref{lem:lp} with intervals $I_j$ and probabilities
$\pi_j$. Take $d$ as in Theorem~\ref{thm:budget}.
For each interval with $|I_j|>2d$, use the construction
of Lemma~\ref{lem:books} with $\lambda_j=(1-1/n)\pi_j$.
Assign the remaining probability to branch zero.
If no interval qualifies, use only branch zero.

The factor $1-1/n$ leaves room for the error
in~\eqref{eq:bookcost}. The choice of $d$ gives
$dh\ge6$ and
\[
 (2dh+6)2^{-dh}\le 4\cdot 2^{-dh/2}\le t/(2n^2).
\]
The first inequality follows since $(2x+6)2^{-x/2}$
decreases for $x\ge6$. Weighting the loss bound by
$w_k$ and summing over $k$ gives
\begin{align*}
 \frac{\E_{\mathcal C,Z}R_w(P_Z,f)}{h}
 &\le (1-1/n)\sum_j\pi_jw(I_j)+\frac{t}{2n}\\
 &\le (1-1/(2n))t,
\end{align*}
where we used $\sum_k w_k=n$ and feasibility
in~\eqref{eq:lp}.

We can therefore fix codebooks for which the mean over
$Z$ satisfies the same bound. By Markov's inequality,
the event
\[
 E=\{R_w(P_Z,f)\le\epsilon\}
\]
has probability at least $1/(2n)$. Retain only the
indices in $E$, keeping $f$ fixed so that the loss
bound continues to hold for every retained source.

We next bound how much $X$ still reveals about $Z$.
Let $H_E$ and $I_E$ denote entropy and mutual information
under the prior conditioned on $E$. The bin indices
may become dependent, but each bin probability can
increase by a factor of at most $2n$. Thus for each
codebook $j$,
\begin{align*}
 \Pr(Z_j=z_j\mid E)&\le 2nq^{-(|I_j|-2d)},\\
 H_E(Z_j)&\ge (|I_j|-2d)h-\log(2n).
\end{align*}

Since $E$ depends only on $Z$, $J$ remains independent
of $Z$. On branch $j\ne0$, knowing $X$ and $J$
determines $Z_j$. Withholding $J$ costs at most
$\log 3$ bits since there are at most three branches.
Thus
\begin{align*}
 I_E(Z;X)
 &\ge I_E(Z;X,J)-H_E(J)\\
 &\ge\sum_{j:\,|I_j|>2d}\lambda_j H_E(Z_j)-\log 3.
\end{align*}
The original intervals have mean length $\U(w,t)$.
Shortening them costs at most $2d$ symbols on average.
The factor $1-1/n$ costs at most one more symbol
since $\U(w,t)\le n$. Hence
\[
 (1-1/n)\sum_j\pi_j(|I_j|-2d)_+
 \ge\U(w,t)-2d-1.
\]
Since $\sum_j\lambda_j\le1$, restricting the prior
and withholding $J$ together cost at most
$\log(2n)+\log 3=\log(6n)$ bits in this bound. Thus
\[
 I_E(Z;X)\ge h\U(w,t)-(2d+1)h-\log(6n).
\]

Finally, let $Q_E=\E[P_Z\mid E]$. For any converter
with output $\widehat Q=\Phi(f)$,~\eqref{eq:mixture} gives
\[
 \E[D(P_Z\|\widehat Q)\mid E]
 =I_E(Z;X)+D(Q_E\|\widehat Q).
\]
Since every retained source is feasible, the worst-case
redundancy is at least this average. Hence
$\G(w,\epsilon)\ge I_E(Z;X)$, proving~\eqref{eq:sandwich}.
The mixture $Q_E$ enters only this last calculation.
The predictor $f$ still gives the conditionals of $Q$,
so the lower bound also holds for consistent predictions.
\end{proof}

\subsection{Sharpness of the Logarithmic Error}

For fixed $q$ and $\epsilon>0$, Theorem~\ref{thm:budget}
bounds the approximation error by $O(\log n)$ bits.
To see why this order is necessary, consider a test
that reveals zero or one symbol. Since $[2,n)$ has
weight zero, $\U(w,t)\ge n-2$. Yet the two tested
lengths give a joint prediction for every pair of
symbols. We can use these predictions to code disjoint
pairs throughout the record.

\begin{proposition}[Sharpness of the interval bound]
\label{prop:sharp}
Fix $q\ge2$ and $\epsilon>0$. For $n\ge2$, let
$w_0=w_1=n/2$ and $w_k=0$ for $k\ge2$. Then
\[
 h\U(w,\epsilon/h)-\G(w,\epsilon)
 =\log n+O_{q,\epsilon}(1).
\]
Together with Theorem~\ref{thm:budget}, this gives a
worst-case approximation error of $\Theta(\log n)$
bits over all tests.
\end{proposition}

\begin{proof}
Each tested length has weight $n/2$, so every interval
satisfies $|I|\le n-2+2w(I)/n$. Choosing $[0,n)$ with
probability $\min\{1,t/n\}$ and $[2,n)$ otherwise
attains the resulting bound
\[
 \U(w,t)=n-2+2\min\{1,t/n\}.
\]
It remains to show that
$\G(w,\epsilon)=nh-\log n+O_{q,\epsilon}(1)$.

\emph{Upper bound on redundancy.}
For $i\ne j$, let $P_{ij}$ be the law of $(X_i,X_j)$.
The product
\[
 g_{ij}(a,b)=f_{i,\varnothing}(a)f_{j,\{i\}}(b\mid a)
\]
defines a joint law even for an inconsistent table.
Averaging the KL chain rule over uniform ordered pairs
gives
\[
 \E_{i\ne j}D(P_{ij}\|g_{ij})
 =r_0(P,f)+r_1(P,f)=\frac{2R_w(P,f)}{n}.
\]

For each permutation, group consecutive positions into
$m=\lfloor n/2\rfloor$ disjoint pairs and multiply their
pair laws $g_{ij}$. If $n$ is odd, code the remaining
symbol uniformly. Average the resulting joint laws over
permutations to obtain $\widehat Q$.

Let $V$ be uniform on $\cX^2$. For a random permutation,
coding each pair with its true law would save
\[
 A=m\E_{i\ne j}D(P_{ij}\|V)
\]
bits on average relative to uniform coding.
Using $g_{ij}$ instead costs $2mR_w(P,f)/n\le\epsilon$
bits on average for a feasible source. By convexity of
$D(P\|\cdot)$,
\begin{align*}
 D(P\|\widehat Q)
 &\le nh-A+\frac{2m}{n}R_w(P,f)-H_P(X)\\
 &\le nh+\epsilon-A-H_P(X).
\end{align*}

It suffices to prove $A+H_P(X)\ge\log n-2$. If $A$
is small, the pair laws are close to uniform on average.
We show that this makes two independent records unlikely
to coincide, forcing $H_P(X)$ to be large.

Identify the symbols with the $q$th roots of unity.
Under $V$, $X_i\overline{X_j}$ has mean zero and
modulus one. Pinsker's inequality gives
\[
 \big|\E_P X_i\overline{X_j}\big|^2
 \le\|P_{ij}-V\|_1^2
 \le 2(\ln 2)D(P_{ij}\|V).
\]
Let $X'$ be an independent copy of $X$. When $X=X'$,
the sum below equals $n$. Expanding its squared modulus
and using independence gives
\begin{align*}
 n^2\Pr(X=X')
 &\le\E\Big|\sum_i X_i\overline{X'_i}\Big|^2\\
 &=n+\sum_{i\ne j}\big|\E_P X_i\overline{X_j}\big|^2\\
 &\le n\big(1+4(\ln 2)A\big),
\end{align*}
where the last step uses $n-1\le2m$. Jensen's inequality
and $1+4(\ln 2)A\le4\cdot 2^A$ now give
\[
 H_P(X)\ge-\log\Pr(X=X')\ge\log n-A-2.
\]
Thus $\G(w,\epsilon)\le nh-\log n+\epsilon+2$.

\emph{Matching lower bound.}
We seek a source supported on only $O(n)$ records
so that its entropy is small. Its pair laws must still
be close enough to uniform to pass the test when $f$
predicts uniformly on every query. For this choice of
$f$, we have $g_{ij}=V$ and
\[
 R_w(P,f)=\frac n2\E_{i\ne j}D(P_{ij}\|V).
\]
Take $P$ to be the empirical law of $M$ independent
uniform records. Each count $MP_{ij}(a,b)$ has law
$\Bin(M,q^{-2})$. Using $\ln x\le x-1$ and the binomial
variance gives
\[
 (\ln 2)\E D(P_{ij}\|V)
 \le q^2\E\|P_{ij}-V\|_2^2=\frac{q^2-1}{M}.
\]
For $M=\lceil n(q^2-1)/(2\epsilon\ln 2)\rceil$,
we have $\E R_w(P,f)\le\epsilon$. Fix a realization
meeting the constraint. Its entropy is at most $\log M$.

Multiplying each coordinate by a fixed $q$th root of
unity preserves every pair divergence from $V$.
Thus all $q^n$ coordinatewise shifts give feasible
sources with the same table $f$. Choosing the shift
$Z$ uniformly makes $X$ uniform on $\cX^n$, while
$H(X\mid Z)=H_P(X)$. By~\eqref{eq:mixture},
\[
 \G(w,\epsilon)\ge I(Z;X)=nh-H_P(X)\ge nh-\log M.
\]
Since $\log M=\log n+O_{q,\epsilon}(1)$, this matches
the upper bound up to a constant. Subtracting from
$h\U(w,t)=nh+O_{q,\epsilon}(1)$ proves the claim.
\end{proof}

\section{Visibility Laws and Replacement Design}
\label{app:rates}

Appendix~\ref{app:budget} reduces the study of limiting
redundancy to the interval program. For fixed $q$ and
$t_n=\epsilon_n/h>0$ with $\log^+(1/t_n)=o(n)$,
Theorem~\ref{thm:budget} gives
\[
 \frac{\G(w,\epsilon_n)}{nh}
 =\frac{\U(w,t_n)}{n}+o(1)
\]
uniformly over tests $w$. We show how gaps in the
revealing rates give rise to long intervals of small
weight and how to use these gaps to allocate
replacement queries.

\subsection{From Interval Weights to Gaps in Revealing Rates}

For an arbitrary test, we first determine how often
a feasible law in~\eqref{eq:lp} can select a long
interval. This gives a quantitative version of
Corollary~\ref{cor:criterion}.

\begin{proof}[Proof of Corollary~\ref{cor:criterion}]
Fix $0<c\le1$ and let $W_n(c)$ be the minimum weight
of an interval of length at least $cn$. Since
$W_n(c)\Pr_\pi(|I|\ge cn)\le\E_\pi w(I)$, every
feasible law $\pi$ satisfies
\[
 \Pr_\pi(|I|\ge cn)\le
 \min\{1,t_n/W_n(c)\}=:\alpha_n(c),
\]
where $t_n/0=\infty$. This bound is attained by choosing
a minimizing interval with probability $\alpha_n(c)$
and the empty interval otherwise. Hence
\[
 c\alpha_n(c)\le\frac{\U(w,t_n)}{n}
 \le c+(1-c)\alpha_n(c).
\]
The upper bound follows by splitting the expectation
according to whether $|I|\ge cn$. Since $c$ can be
arbitrarily small, $\U(w,t_n)/n$ vanishes exactly when
$\alpha_n(c)\to0$ for every fixed $0<c\le1$, which
is~\eqref{eq:criterion}.
\end{proof}

To locate intervals of small weight under~\eqref{eq:bin},
recall that we draw $p\sim\mu$ and reveal each nontarget
symbol independently with probability $p$. The visible
fraction concentrates near $p$, so the location of
the interval relative to the support of $\mu$ matters.

Write $\mathcal F=\supp\mu\cup\{0,1\}$. The gaps are
the components of $[0,1]\setminus\mathcal F$. Since
their lengths sum to at most one, any positive supremum
is attained. For an interval $B\subseteq[0,1]$, let
\[
 B[n]=\{k\in\{0,\ldots,n-1\}:k/n\in B\}.
\]

\begin{lemma}[Weights of intervals]
\label{lem:mass}
Under~\eqref{eq:bin}--\eqref{eq:budget}, the following
hold for any fixed interval $B$.
\begin{enumerate}
\item $w(B[n])/t_n\to\infty$ if $B$ is open in $(0,1)$
and meets $\mathcal F$.
\item $w(B[n])/t_n\to0$ if $B$ is closed and lies
strictly inside a gap.
\end{enumerate}
\end{lemma}

\begin{proof}
Given $p$, the visible length $K$ has law $\Bin(n-1,p)$,
so $w(B[n])=n\Pr(K/n\in B)$ after averaging over $p$.
Since $|\E[K/n\mid p]-p|\le1/n$, Hoeffding's
inequality~\cite{hoeffding} gives, for fixed $\eta>0$
and all sufficiently large $n$,
\[
 \Pr(|K/n-p|\ge\eta\mid p)\le2\exp(-n\eta^2/2)
\]
uniformly in $p$.

In the first case, $B$ contains a closed subinterval
of positive $\mu$-mass at a positive distance from the
boundary of $B$. For rates in this subinterval, $K/n\in B$
with probability tending uniformly to one. Hence
$w(B[n])$ grows at least linearly, while $t_n=o(n)$.

In the second case, $B$ has positive distance from
$\supp\mu$. Thus $w(B[n])\le2n\exp(-cn)$ for some
$c>0$, which is $o(t_n)$ by $\log^+(1/t_n)=o(n)$.
\end{proof}

We also need the following consequence for intervals
that vary with $n$. Let $I_n=[a_n,b_n)$ satisfy
$w(I_n)=O(t_n)$, with $a_n/n\to a$ and $b_n/n\to b$.
If $a<b$, then $(a,b)$ lies in a single gap. Indeed,
if $(a,b)$ met $\mathcal F$, we could choose an open
interval $B$ around a support point with
$\overline B\subset(a,b)$. Then $B[n]\subseteq I_n$
eventually, contradicting Lemma~\ref{lem:mass}.

\begin{proof}[Proof of Corollary~\ref{cor:rates}]
For $0<c<g_1$, choose a closed interval $B$ of length
$c$ strictly inside a gap. By Lemma~\ref{lem:mass},
$w(B[n])=o(t_n)$, so we can select $B[n]$ with
probability one for large $n$. Since $|B[n]|/n\to c$,
letting $c\uparrow g_1$ gives the lower bound. If
$g_1=0$, nonnegativity suffices.

For the upper bound, use Lemma~\ref{lem:lp} to choose
an optimal law in~\eqref{eq:lp} on at most two intervals.
Add the empty interval with probability zero if needed.
Along a subsequence attaining the upper limit of
$\U(w,t_n)/n$, pass to a further subsequence on which
the probabilities and normalized endpoints converge.

By feasibility, each interval of positive limiting
probability has weight $O(t_n)$, so its limiting
normalized length is at most $g_1$ by the observation
above. The other intervals contribute $o(1)$ to the
normalized mean length. Thus $\U(w,t_n)/n\to g_1$,
proving~\eqref{eq:rate-limit}.

Now fix $n$ and let the tolerance tend to zero.
If $\mu((0,1))>0$, then $\min_k w_k>0$. By~\eqref{eq:chain},
\[
 \G(w,\epsilon)\le\epsilon/\min_k w_k.
\]
Thus $\G(w,0)=0$ and $\G(w,\epsilon)\to0$ as
$\epsilon\downarrow0$ for fixed $n$. The factor
$1/\min_k w_k$ can grow with $n$.
\end{proof}

If the support of $\mu$ contains exactly $J$ interior
rates, the $J+1$ gaps sum to one. Their maximum is at
least $1/(J+1)$, with equality exactly when the rates
are $j/(J+1)$ for $j=1,\ldots,J$.

\subsection{Designing a Test at Finite Length}

Equal spacing suggests spreading queries uniformly
over visible lengths. When we can choose the entire
test, this is optimal for every $n$.

\begin{proposition}[Free choice of the test]\label{prop:free}
For any $\epsilon\ge0$,
\[
 \min_w\G(w,\epsilon)=\min\{\epsilon,nh\}.
\]
Choosing the visible length uniformly, so $w_k=1$ for
all $k$, attains the minimum.
\end{proposition}

\begin{proof}
For uniform lengths,~\eqref{eq:chain} bounds the
redundancy by $\epsilon$. The uniform joint law gives
the alternative bound $nh$.

To show that no test can do better, we make the excess
loss the same at every length. Set $c=\min\{\epsilon/n,h\}$
and identify $\cX$ with the cyclic group of order $q$.
Choose a law $A$ on this group with entropy $h-c$.
Such a law exists by continuity along the segment
from a point mass to the uniform law.

Let $V\sim A^{\otimes n}$ and let $Z$ be independent
and uniform on $\cX^n$. Put $X=Z+V$ and let $P_z$
be the law of $X$ given $Z=z$. Under $P_z$, the
symbols are independent and each has entropy $h-c$.
The common table $f$ that always predicts uniformly
therefore satisfies
\[
 r_k(P_z,f)=c,\qquad R_w(P_z,f)=nc\le\epsilon
\]
for every $k$, $z$ and test $w$. Averaging over $Z$
makes $X$ uniform, so~\eqref{eq:mixture} gives
\[
 \G(w,\epsilon)\ge I(Z;X)=nh-n(h-c)=nc.\qedhere
\]
\end{proof}

We can also sample the visible length uniformly by
drawing $p$ uniformly from $[0,1]$ in~\eqref{eq:bin}, since
\[
 w_k=n\binom{n-1}{k}\int_0^1 p^k(1-p)^{n-1-k}\,dp=1.
\]

Now suppose we can replace only a fraction of the
queries. Given $w$ and $\rho_n$ in~\eqref{eq:new},
we choose the replacement law $u$ to minimize
$\U(\widetilde w,t_n)$. For a fixed interval law $\pi$,
the expected replacement weight is
\[
 n\rho_n\E_\pi u(I)
 =n\rho_n\sum_k u_k\Pr_\pi(k\in I).
\]
This is largest when all replacement queries use a
length with the highest probability of belonging to
$I$. If $\pi$ remains feasible under this choice, its
mean length is a lower bound for every allocation.
The next proposition shows that the best such lower
bound is exact.

\begin{proposition}[Finite design program]\label{prop:lpdesign}
For any test $w$, $t_n>0$ and $0\le\rho_n\le1$, let
$V_n=\inf_u\U(\widetilde w,t_n)$. Then $V_n$ is the
maximum of $\E_\pi|I|$ over interval laws $\pi$
satisfying
\begin{equation}\label{eq:designLP}
 (1-\rho_n)\E_\pi w(I)
 +n\rho_n\max_k\Pr_\pi(k\in I)\le t_n.
\end{equation}
In bits, this gives
\[
 0\le hV_n-\G^\star\le (2d+1)h+\log(6n),
\]
with $d$ as in Theorem~\ref{thm:budget} for $t=t_n$.
\end{proposition}

\begin{proof}
Write $\rho=\rho_n$ and $t=t_n$. If all replacement
queries use length $k$, the weight of $I$ becomes
\[
 A_{Ik}=(1-\rho)w(I)+n\rho\one\{k\in I\}.
\]
For general $u$, we have $\widetilde w(I)=\sum_k u_k A_{Ik}$.
By Lemma~\ref{lem:lp}, computing $V_n$ amounts to
minimizing $Ct+B$ over $C\ge0$, $B$ and $u$ subject to
$B+C\widetilde w(I)\ge|I|$ for every $I$.

The products $Cu_k$ are the only nonlinear terms.
Set $y_k=Cu_k$, so $C=\sum_k y_k$. This gives the
linear program
\[
 \begin{aligned}
 &\min_{y\ge0,\,B}\quad t\sum_k y_k+B\\
 &\text{subject to}\quad B+\sum_k A_{Ik}y_k\ge|I|
 \quad\text{for all }I.
 \end{aligned}
\]
Conversely, for nonzero $y\ge0$, set $u_k=y_k/\sum_\ell y_\ell$.
Normalizing a nonzero minimizer thus gives an allocation
minimizing $\U(\widetilde w,t_n)$. If $y=0$ is optimal,
any $u$ works.

The empty interval implies $B\ge0$, and $B=n$ with
$y=0$ is feasible, so the optimum is finite. To express
it in terms of interval laws, assign a nonnegative
dual variable $\pi_I$ to each interval. Treating $B$
as free gives $\sum_I\pi_I=1$. The dual therefore
maximizes $\E_\pi|I|$ subject to
\[
 \sum_I\pi_I A_{Ik}
 =(1-\rho)\E_\pi w(I)+n\rho\Pr_\pi(k\in I)\le t
\]
for every $k$. Taking the maximum over $k$ gives
the constraint in~\eqref{eq:designLP}. Strong duality
proves the identity for $V_n$. Since the error
in~\eqref{eq:sandwich} is uniform in $u$, the same
bound holds after taking infima over $u$.
\end{proof}

\subsection{Optimal Replacement for a Given Rate Distribution}

Proposition~\ref{prop:lpdesign} applies to any test $w$.
For an explicit allocation, suppose the original test
draws a rate and reveals each nontarget symbol
independently at that rate, as in~\eqref{eq:bin}.
We also assume~\eqref{eq:budget}. The replacement
law $u$ remains unrestricted.

\begin{proof}[Proof of Theorem~\ref{thm:design}]
By Proposition~\ref{prop:lpdesign}, it suffices to
prove $V_n/n\to F(\tau)$. First suppose $0<\tau<\infty$,
so $\rho_n=\tau_n t_n/n\to0$.

\emph{Lower bound for every allocation.}
Choose a closed interval strictly inside each of
finitely many gaps. By Lemma~\ref{lem:mass}, the
corresponding intervals of visible lengths have
original weight $o(t_n)$. Select them with probabilities
$\lambda_j$ and the empty interval otherwise. Since
the intervals are disjoint,
\[
 \max_k\Pr_\pi(k\in I)\le\max_j\lambda_j.
\]
Thus the replacement term in~\eqref{eq:designLP},
divided by $t_n$, is at most $\tau_n\max_j\lambda_j$.
This suggests capping each probability at $1/\tau$
and making each interval nearly as long as its gap.
To maximize the resulting mean length, we consider
\begin{equation}\label{eq:selection}
 \max_{\substack{\sum_j\lambda_j\le1\\
                  0\le\lambda_j\le1/\tau}}
 \sum_j\lambda_jg_j.
\end{equation}

We give as much probability as possible to the largest
gaps. Specifically, let $m=\lfloor\tau\rfloor$ and
$z=g_{m+1}$. Set
\[
 \lambda_j=
 \begin{cases}
  1/\tau,&1\le j\le m,\\
  (\tau-m)/\tau,&j=m+1,\\
  0,&j>m+1.
 \end{cases}
\]
Any probability assigned to a gap of length zero
goes to the empty interval. This choice gives
$F(\tau)$ in~\eqref{eq:top}.

To verify optimality, split each gap length at a
threshold $y\ge0$. Every feasible choice satisfies
\[
 \sum_j\lambda_jg_j
 \le y\sum_j\lambda_j+\sum_j\lambda_j(g_j-y)_+
 \le y+\frac{S(y)}{\tau},
\]
where $S(y)=\sum_j(g_j-y)_+$. Our choice attains
the last bound at $y=z$. Hence
\begin{equation}\label{eq:threshold}
 F(\tau)=\min_{y\ge0}\left\{y+\frac{S(y)}{\tau}\right\}
        =z+\frac{S(z)}{\tau}.
\end{equation}

To make this choice feasible at finite $n$, fix
$\eta>0$ and $0<\delta<1$. For each selected gap of positive
length, take a closed interval $B_j$ strictly inside
it of length at least $g_j-\eta$. Assign $I_{j,n}=B_j[n]$
probability $(1-\delta)\lambda_j$ and put the remaining
probability on the empty interval.

The factor $1-\delta$ leaves room for the original
weight and for the difference between $\tau_n$ and
$\tau$. Indeed, dividing the left side of~\eqref{eq:designLP}
by $t_n$ gives at most $o(1)+(1-\delta)\tau_n/\tau$,
which is less than one for all sufficiently large $n$.
Since $|I_{j,n}|/n\to |B_j|$, we obtain
\[
 \liminf_{n\to\infty}V_n/n\ge(1-\delta)(F(\tau)-\eta).
\]
Letting $\delta,\eta\downarrow0$ proves the lower bound.
The interval law is common to all $u$, but the codebooks
in Theorem~\ref{thm:budget} may depend on the chosen test.

\emph{An allocation attaining the bound.}
We first check when the retained queries alone suffice.
For any allocation, dropping the replacement term from
the weight constraint gives
\[
 \U(\widetilde w,t_n)\le
 \U\bigl(w,t_n/(1-\rho_n)\bigr)
\]
for all sufficiently large $n$. The modified tolerance
still satisfies~\eqref{eq:budget}, so the right side
divided by $n$ tends to $g_1$ by the proof of
Corollary~\ref{cor:rates}. This proves the upper bound
whenever $F(\tau)=g_1$, in particular when $S(z)=0$.

Suppose $S(z)>0$. We used $\lambda_j$ to select
intervals for the lower bound. We now choose the
probability $\beta_j$ of assigning a replacement query
to gap $j$.

Every $\pi$ feasible under $\widetilde w$ satisfies
$\E_\pi u(I)\le1/\tau_n$. To obtain the upper bound
$z+S(z)/\tau$ by averaging, it suffices to ensure
that each limiting interval of length $\ell$ and
replacement probability $\gamma$ satisfies
\[
 \ell\le z+S(z)\gamma.
\]
For this inequality to hold on a whole gap, we need
\[
 \beta_j\ge\frac{(g_j-z)_+}{S(z)}.
\]
These lower bounds sum to one, so equality must hold
for each gap. This gives~\eqref{eq:alloc}.

To ensure the same inequality for every subinterval,
spread $\beta_j$ uniformly over gap $j$. Let $\nu$ be
the resulting distribution on $[0,1]$. A subinterval
of length $\ell$ in a gap of length $g_j>0$ has
probability $\gamma=\beta_j\ell/g_j$, so
\[
 \ell-S(z)\gamma
 =\ell\left(1-\frac{(g_j-z)_+}{g_j}\right)\le z.
\]

To implement this rule, draw $x\sim\nu$ and take $u$
to be the law of $\lfloor nx\rfloor$. For $I_n=[a_n,b_n)$
with $a_n/n\to a$ and $b_n/n\to b$, we have
\[
 u(I_n)=\nu([a_n/n,b_n/n))\longrightarrow\nu((a,b))
\]
because $\nu$ has no atoms.

For this $u$, choose an optimal law for
$\U(\widetilde w,t_n)$ supported on at most two intervals.
As in Corollary~\ref{cor:rates}, take a subsequence
attaining the normalized upper limit along which the
probabilities and normalized endpoints converge.
Each interval of positive limiting probability has
$\widetilde w(I_n)=O(t_n)$ and hence $w(I_n)=O(t_n)$
since $\rho_n\to0$. If $a<b$, its limiting interior
lies in a single gap, so the subinterval bound applies.
The same inequality is immediate if $a=b$. Thus
\[
 b-a\le z+S(z)\nu((a,b)).
\]
Averaging over the limiting intervals and using
$\E_\pi u(I)\le1/\tau_n$ gives
\[
 \limsup_{n\to\infty}\frac{\U(\widetilde w,t_n)}{n}
 \le z+\frac{S(z)}{\tau}=F(\tau).
\]
Since $V_n\le\U(\widetilde w,t_n)$, the bounds match.

It remains to consider the endpoint budgets.
If $\tau=0$, every interval receives at most
$n\rho_n=o(t_n)$ replacement weight. For $g_1>0$,
take a closed interval $B$ strictly inside a largest
gap. Since $w(B[n])=o(t_n)$, we can select $B[n]$
with probability one for large $n$. Taking $|B|$
arbitrarily close to $g_1$ gives the lower bound.
The retained queries give the upper bound $g_1$
even when $g_1=0$.

If $\tau=\infty$, uniform replacement gives
$\widetilde w(I)\ge\rho_n|I|$ for every $I$. Hence
\[
 0\le V_n/n\le t_n/(n\rho_n)=1/\tau_n\to0.\qedhere
\]
\end{proof}

For $0<\tau<\infty$ and $S(z)>0$, the allocation above
reveals exactly $\lfloor nx\rfloor$ symbols given
$x\sim\nu$. We can achieve the same limit by drawing
$p\sim\nu$ and revealing each nontarget symbol
independently with probability $p$. The visible length
$K$ then satisfies $K/n-p\to0$ in probability. Since
$\nu$ has no atoms, the interval probabilities again
converge to $\nu((a,b))$, although the two rules can
differ at finite $n$.

\subsection{Uniform Replacement and the Required Budget}

Uniform replacement draws the visible length uniformly
from $\{0,\ldots,n-1\}$. The replacement weight of an
interval then depends only on its length.

\begin{proof}[Proof of Corollary~\ref{cor:uniform}]
For $u_k=1/n$, $\widetilde w(I)\ge\rho_n|I|$, giving
$\U(\widetilde w,t_n)/n\le1/\tau_n$ when $\rho_n>0$.
For finite $\tau$, the retained queries also bound
the upper limit by $g_1$ as in Theorem~\ref{thm:design}.
This gives the upper bound $\min\{g_1,1/\tau\}$.

To attain this bound in the limit, fix
$0<c<\min\{g_1,1/\tau\}$ and choose a closed interval
$B$ of length $c$ strictly inside a gap. By
Lemma~\ref{lem:mass},
\[
 \frac{\widetilde w(B[n])}{t_n}
 =o(1)+\tau_n\frac{|B[n]|}{n}\longrightarrow\tau c<1.
\]
Thus $B[n]$ is feasible with probability one for large
$n$. Letting $c$ approach the minimum gives the lower
bound. If the minimum is zero, nonnegativity suffices.
Theorem~\ref{thm:budget} transfers the limit to
$\G(\widetilde w,\epsilon_n)/(nh)$.
\end{proof}

The formula for $F$ gives the least budget needed to
reach a given redundancy fraction. Comparing $F$ with
the limit for uniform replacement also tells us when
this simpler allocation is optimal.

\begin{proposition}[Budget and uniformity]\label{prop:budget}
For $0<x<g_1$, the least normalized budget that gives
a limiting redundancy fraction at most $x$ is
\begin{equation}\label{eq:inverse}
 \min_{0\le y<x}\frac{S(y)}{x-y}.
\end{equation}
For $0<\tau<\infty$, uniform replacement is
asymptotically optimal if and only if
\[
 \begin{cases}
 g_{\lceil\tau\rceil}=g_1,&\tau g_1\le1,\\
 \sum_{j=1}^{\lfloor\tau\rfloor}g_j=1,&\tau g_1\ge1.
 \end{cases}
\]
The two criteria agree when $\tau g_1=1$.
\end{proposition}

\begin{proof}
For $0<\tau<\infty$,~\eqref{eq:threshold} gives
$F(\tau)\le x$ exactly when $y+S(y)/\tau\le x$ for
some $y\ge0$. Since $S(x)>0$, we must have $y<x$.
Solving for $\tau$ gives
$\tau\ge S(y)/(x-y)$. The function $S$ is continuous
by dominated convergence since $\sum_jg_j\le1$.
The ratio tends to infinity as $y\uparrow x$, so
the minimum in~\eqref{eq:inverse} is attained.

To determine when uniform replacement is optimal,
compare Corollary~\ref{cor:uniform} with~\eqref{eq:top}.
If $\tau g_1\le1$, uniform replacement gives $g_1$.
The weighted average equals $g_1$ exactly when every
gap with positive weight has length $g_1$.

If $\tau g_1\ge1$, uniform replacement gives $1/\tau$.
Equality requires the numerator of~\eqref{eq:top}
to equal one. Since $\sum_jg_j\le1$ and the coefficient
of $g_{m+1}$ is strictly less than one, this happens
exactly when $\sum_{j=1}^m g_j=1$, where
$m=\lfloor\tau\rfloor$.
\end{proof}

\subsection{Varying Budgets and Revealing Rates}

The expression in~\eqref{eq:top} is continuous across
each positive integer and constant near zero. Since
$F(\tau)\le1/\tau$, $F$ is continuous on $[0,\infty]$.
Applying Theorem~\ref{thm:design} along convergent
subsequences of $\tau_n$ gives
\[
 \frac{\G^\star}{nh}=F(\tau_n)+o(1)
\]
even when $\tau_n$ does not converge.

The revealing rates may also vary with $n$. For positive
tolerances, the proofs use the rate distribution only
through Lemma~\ref{lem:mass}.
Thus the limits in Corollaries~\ref{cor:rates}
and~\ref{cor:uniform} and Theorem~\ref{thm:design}
continue to hold under~\eqref{eq:budget} for any
sequence of tests satisfying the two estimates in
that lemma for a fixed closed set $\mathcal F$
containing $0$ and $1$. The gaps are the components
of $[0,1]\setminus\mathcal F$.

For example, suppose finitely many revealing rates
vary with $n$ and each converges. Let $\mathcal F$
consist of their limits and the two endpoints. For
each interior limit $r$, let $a_{r,n}$ be the total
probability of the rates converging to $r$. Assume
$na_{r,n}/t_n\to\infty$. An open interval
containing $r$ eventually contains these rates at a
fixed positive distance from its boundary. A closed
interval strictly inside a gap stays a positive
distance from all the rates. The concentration argument
in Lemma~\ref{lem:mass} therefore applies again.
Additional rates with total probability $o(t_n/n)$
contribute only $o(t_n)$ weight to any interval.

Weak convergence of the visible fraction alone does
not control interval weights on the scale of $t_n$.
For a fixed $\mu$ with $g_1>0$, consider uniform
replacement with $\rho_n\to0$ and $\tau_n\to\infty$.
Since only a vanishing fraction of queries changes,
$K/n$ still converges in distribution to $\mu$.
Yet Corollaries~\ref{cor:rates} and~\ref{cor:uniform}
give limiting redundancy fractions of $g_1$ before
replacement and zero afterward.

For example, take $p=1/2$ and $\rho_n=\sqrt{t_n/n}$
for large $n$. Then $\tau_n=\sqrt{n/t_n}\to\infty$.
The visible fraction still concentrates at $1/2$,
while the limiting redundancy fraction drops from
$1/2$ to zero.

%% file: references.bib
@article{heckerman2000,
  author  = {David Heckerman and David Maxwell Chickering and Christopher Meek and Robert Rounthwaite and Carl Kadie},
  title   = {Dependency networks for inference, collaborative filtering, and data visualization},
  journal = {J. Mach. Learn. Res.},
  volume  = {1},
  pages   = {49--75},
  year    = {2000},
  url     = {https://jmlr.org/papers/v1/heckerman00a.html}
}

@inproceedings{maskgit,
  author    = {Huiwen Chang and Han Zhang and Lu Jiang and Ce Liu and William T. Freeman},
  title     = {{MaskGIT}: Masked generative image transformer},
  booktitle = {Proc. IEEE/CVF Conf. Comput. Vis. Pattern Recognit. (CVPR)},
  pages     = {11315--11325},
  year      = {2022},
  doi       = {10.1109/CVPR52688.2022.01103}
}

@article{gelman1993,
  author  = {Andrew Gelman and T. P. Speed},
  title   = {Characterizing a joint probability distribution by conditionals},
  journal = {J. Roy. Statist. Soc. Ser. B},
  volume  = {55},
  number  = {1},
  pages   = {185--188},
  year    = {1993},
  doi     = {10.1111/j.2517-6161.1993.tb01477.x}
}

@inproceedings{torroba2023,
  author    = {Torroba Hennigen, Lucas and Kim, Yoon},
  title     = {Deriving language models from masked language models},
  booktitle = {Proc. 61st Annu. Meeting Assoc. Comput. Linguist. (ACL), Vol. 2: Short Papers},
  pages     = {1149--1159},
  year      = {2023},
  doi       = {10.18653/v1/2023.acl-short.99}
}

@article{arnold1998,
  author  = {Barry C. Arnold and D. V. Gokhale},
  title   = {Distributions most nearly compatible with given families of conditional distributions},
  journal = {TEST},
  volume  = {7},
  number  = {2},
  pages   = {377--390},
  year    = {1998},
  doi     = {10.1007/BF02565119}
}

@article{gelman1999,
  author  = {Andrew Gelman and T. P. Speed},
  title   = {Corrigendum: Characterizing a joint probability distribution by conditionals},
  journal = {J. Roy. Statist. Soc. Ser. B},
  volume  = {61},
  number  = {2},
  pages   = {483},
  year    = {1999},
  doi     = {10.1111/1467-9868.00189}
}

@misc{cai2026,
  author       = {Yichao Cai and Javen Qinfeng Shi},
  title        = {An identifiability theory of masked prediction: Mode blindness and mask schedules},
  howpublished = {arXiv:2608.01383v5},
  year         = {2026},
  url          = {https://arxiv.org/abs/2608.01383v5}
}

@article{ilw,
  author  = {Ben Ibinson and Noah Linden and Andreas Winter},
  title   = {All inequalities for the relative entropy},
  journal = {Commun. Math. Phys.},
  volume  = {269},
  number  = {1},
  pages   = {223--238},
  year    = {2007},
  doi     = {10.1007/s00220-006-0081-6}
}

@article{chenyeung,
  author  = {Qi Chen and Raymond W. Yeung},
  title   = {Partition-symmetrical entropy functions},
  journal = {IEEE Trans. Inf. Theory},
  volume  = {62},
  number  = {10},
  pages   = {5385--5402},
  year    = {2016},
  doi     = {10.1109/TIT.2016.2600580}
}

@article{yamamoto,
  author  = {Hirosuke Yamamoto},
  title   = {Secret sharing system using {$(k,L,n)$} threshold scheme},
  journal = {Electron. Commun. Japan, Part I},
  volume  = {69},
  number  = {9},
  pages   = {46--54},
  year    = {1986},
  doi     = {10.1002/ecja.4410690906}
}

@article{ozarowwyner,
  author  = {L. H. Ozarow and A. D. Wyner},
  title   = {Wire-tap channel {II}},
  journal = {AT\&T Bell Labs. Tech. J.},
  volume  = {63},
  number  = {10},
  pages   = {2135--2157},
  year    = {1984},
  doi     = {10.1002/j.1538-7305.1984.tb00072.x}
}

@misc{subramanian2009,
  author       = {Arunkumar Subramanian and Steven W. McLaughlin},
  title        = {{MDS} codes on the erasure-erasure wiretap channel},
  howpublished = {arXiv:0902.3286},
  year         = {2009},
  url          = {https://arxiv.org/abs/0902.3286}
}

@article{hoeffding,
  author  = {Wassily Hoeffding},
  title   = {Probability inequalities for sums of bounded random variables},
  journal = {J. Amer. Statist. Assoc.},
  volume  = {58},
  number  = {301},
  pages   = {13--30},
  year    = {1963},
  doi     = {10.1080/01621459.1963.10500830}
}

@article{reedsolomon,
  author  = {I. S. Reed and G. Solomon},
  title   = {Polynomial codes over certain finite fields},
  journal = {J. Soc. Indust. Appl. Math.},
  volume  = {8},
  number  = {2},
  pages   = {300--304},
  year    = {1960},
  doi     = {10.1137/0108018}
}

@article{lavenant2025,
  author  = {Hugo Lavenant and Giacomo Zanella},
  title   = {Error bounds and optimal schedules for
             masked diffusions with factorized approximations},
  journal = {J. Mach. Learn. Res.},
  volume  = {27},
  number  = {281},
  pages   = {1--30},
  year    = {2026},
  url     = {https://www.jmlr.org/papers/v27/25-2766.html}
}

@inproceedings{chen2026,
  author    = {Sitan Chen and Kevin Cong and Jerry Li},
  title     = {Optimal inference schedules for masked diffusion models},
  booktitle = {Proc. 39th Conf. Learn. Theory (COLT)},
  series    = {Proc. Mach. Learn. Res.},
  volume    = {336},
  pages     = {1279--1311},
  year      = {2026},
  url       = {https://proceedings.mlr.press/v336/chen26e.html}
}

@article{farras2017,
  author  = {Oriol Farr{\`a}s and Torben Brandt Hansen and Tarik Kaced and Carles Padr{\'o}},
  title   = {On the information ratio of non-perfect secret sharing schemes},
  journal = {Algorithmica},
  volume  = {79},
  number  = {4},
  pages   = {987--1013},
  year    = {2017},
  doi     = {10.1007/s00453-016-0217-9}
}

@inproceedings{yoshida2012,
  author    = {Maki Yoshida and Toru Fujiwara and Marc Fossorier},
  title     = {Optimum general threshold secret sharing},
  booktitle = {Information Theoretic Security (ICITS)},
  series    = {Lecture Notes in Computer Science},
  volume    = {7412},
  pages     = {187--204},
  year      = {2012},
  doi       = {10.1007/978-3-642-32284-6_11}
}

@misc{aharoni2026,
  author       = {Ziv Aharoni and Henry D. Pfister},
  title        = {Conservation laws for diffusion models},
  howpublished = {arXiv:2607.10067},
  year         = {2026},
  url          = {https://arxiv.org/abs/2607.10067}
}

@inproceedings{uria2014,
  author    = {Benigno Uria and Iain Murray and Hugo Larochelle},
  title     = {A deep and tractable density estimator},
  booktitle = {Proc. 31st Int. Conf. Mach. Learn. (ICML)},
  series    = {Proc. Mach. Learn. Res.},
  volume    = {32},
  pages     = {467--475},
  year      = {2014},
  url       = {https://proceedings.mlr.press/v32/uria14.html}
}

@article{lindley1952,
  author  = {D. V. Lindley},
  title   = {The theory of queues with a single server},
  journal = {Proc. Cambridge Philos. Soc.},
  volume  = {48},
  number  = {2},
  pages   = {277--289},
  year    = {1952},
  doi     = {10.1017/S0305004100027638}
}

@article{merhav1995,
  author  = {Neri Merhav and Meir Feder},
  title   = {A strong version of the redundancy-capacity theorem of universal coding},
  journal = {IEEE Trans. Inf. Theory},
  volume  = {41},
  number  = {3},
  pages   = {714--722},
  year    = {1995},
  doi     = {10.1109/18.382017}
}

@inproceedings{majid2025,
  author = {Mahbod Majid and Rattana Pukdee and Vishwajeet Agrawal and Burak Var{\i}c{\i} and Pradeep Kumar Ravikumar},
  title = {On the consistent recovery of joint distributions from conditionals},
  booktitle = {Proc. 28th Int. Conf. Artif. Intell. Statist. (AISTATS)},
  volume = {258}, pages = {4708--4716}, year = {2025}
}

@inproceedings{koehler2023,
  author    = {Frederic Koehler and
               Alexander Heckett and
               Andrej Risteski},
  title     = {Statistical efficiency of score matching:
               The view from isoperimetry},
  booktitle = {Proc. Int. Conf. Learn. Represent. (ICLR)},
  year      = {2023}
}

@inproceedings{li2024,
  author    = {Yuchen Li and
               Alexandre Kirchmeyer and
               Aashay Mehta and
               Yilong Qin and
               Boris Dadachev and
               Kishore Papineni and
               Sanjiv Kumar and
               Andrej Risteski},
  title     = {Promises and pitfalls of generative
               masked language modeling:
               Theoretical framework and practical
               guidelines},
  booktitle = {Proc. 41st Int. Conf. Mach. Learn. (ICML)},
  series    = {Proc. Mach. Learn. Res.},
  volume    = {235},
  pages     = {27969--28017},
  year      = {2024}
}

@inproceedings{ou2025,
  author    = {Jingyang Ou and
               Shen Nie and
               Kaiwen Xue and
               Fengqi Zhu and
               Jiacheng Sun and
               Zhenguo Li and
               Chongxuan Li},
  title     = {Your absorbing discrete diffusion
               secretly models the conditional
               distributions of clean data},
  booktitle = {Proc. Int. Conf. Learn. Represent. (ICLR)},
  year      = {2025}
}
